\documentclass[a4paper,11pt]{article}
\usepackage{hyperref}
\usepackage{amsmath, amssymb, graphics, graphicx}
\numberwithin{equation}{section}
\usepackage{color}
\usepackage{physics}
\usepackage{longtable}
\usepackage{multirow}
\usepackage{slashed}
\usepackage{mathtools}
\usepackage{placeins}
\usepackage{booktabs}
\usepackage[normalem]{ulem}
\usepackage[T1]{fontenc}
\usepackage[utf8]{inputenc}

\usepackage{stackengine}
\stackMath

\newcommand{\mathsym}[1]{{}}

\newcommand{\rmd}{\mathrm{d}}

\newcommand{\rme}{\mathrm{e}}

\newcommand{\tte}{\mathtt{e}}
\newcommand{\ttf}{\mathtt{f}}
\newcommand{\tth}{\mathtt{h}}
\newcommand{\ttw}{\mathtt{w}}
\newcommand{\ttv}{\mathtt{v}}
\newcommand{\ttp}{\mathtt{p}}
\newcommand{\ttq}{\mathtt{q}}

\allowdisplaybreaks

\usepackage[shortlabels]{enumitem}

\begin{document}

\begin{titlepage}
\begin{center}
\vspace*{-1.0cm}
\hfill {\footnotesize 11-12-2026}\par
\hfill ZTF-EP-26-11\par 
\vspace{2.0cm}

{\LARGE  {\fontfamily{lmodern}\selectfont \bf Third-Way Extensions of 3D Topologically Massive and General Massive Gravities}} \\[.2cm]

\vskip 1.5cm
{\bf Maro Cvitan$^{a}$, Nihat Sadik Deger$^{b,c}$, Jamal Hammoud$^{a}$ and Jan Rosseel$^{d}$}\\
\vskip 1.2cm

\begin{small}
{}$^a$ \textit{
University of Zagreb Faculty of Science, Department of Physics,\\
Bijeni\v{c}ka 32, 10000 Zagreb, Croatia} \\
\vspace{1mm}

\vspace{5mm}

{}$^b$ \textit{Department of Mathematics, Bogazici University, Bebek, 34342, Istanbul, T\"urkiye} \\
\vspace{1mm}

\vspace{5mm}

{}$^c$ \textit{Feza G\"ursey Center for Physics and Mathematics, Bogazici University, Kandilli, 34684, \\
Istanbul, T\"urkiye} \\
\vspace{1mm}

\vspace{5mm}

{}$^d$ \textit{Division of Theoretical Physics, Ru{\dj}er Bo\v{s}kovi\'c Institute, \\
Bijeni\v{c}ka 54, 10000 Zagreb, Croatia} \\
\vspace{4mm}
{\texttt{mcvitan[at]phy.hr, sadik.deger[at]bogazici.edu.tr, jhammoud[at]phy.hr, Jan.Rosseel[at]irb.hr}}

\end{small}

\end{center}

\vskip .5cm
\begin{abstract}
\vskip.1cm\noindent

We construct third-way consistent deformations of 3D Topologically Massive and General Massive gravities whose field equations are 4th and 5th order in derivatives of the metric, respectively. Linearizing them around their AdS vacua, we show that generically there are  2 and 3 massive graviton modes, respectively, in addition to two massless modes. We then study their unitarity properties and find that they are similar to the original models. Namely, they can be ghost- and tachyon-free, but when that happens, their dual CFTs cannot have both central charges positive. We also construct wave solutions at special points of parameter spaces of these theories where masses degenerate, which result in logarithmic modes. We find that at some of these points one or both of the central charges of the dual CFT vanish.

\end{abstract}

\end{titlepage}

\tableofcontents
\vspace{5mm}
\hrule

\section{Introduction}

Three-dimensional (3D) massive gravity theories have been a source of inspiration in investigations of challenging issues in quantum gravity for a long time. Their field equations contain higher-curvature terms, and when linearized around their maximally symmetric Minkowski or Anti-de Sitter (AdS) vacua, they typically give rise to propagating massive graviton modes, unlike Einstein gravity in 3D, which is topological \cite{Achucarro:1987vz,Witten:1988hc}. However, as in 4-dimensional examples \cite{Stelle:1976gc, Stelle:1977ry}, these modes are generically ghostlike. Over time, a few notable ghost-free exceptions were discovered, the first being Topologically Massive Gravity (TMG) \cite{Deser:1982vy, Deser:1981wh} with a single massive mode and, more recently, New (NMG) and General (GMG) Massive Gravities  \cite{Bergshoeff:2009hq, Bergshoeff:2009aq} with two massive modes.\,\footnote{The GMG action is an extension of the parity-even NMG action with the gravitational Chern-Simons term which is parity-odd;  hence its field equation contains an extra 3-derivative tensor called the Cotton tensor.} Despite the fact that TMG and NMG/GMG have equations of motion that are of 3rd- and 4th-order in derivatives, they are still ghost- and tachyon-free in particular regions of their parameter space. However, in these parameter regions, the two central charges of their putative dual two-dimensional (2D) conformal field theories (CFTs) can not be both positive, so that these 2D boundary CFTs are not unitary. The impossibility to achieve unitarity both in the 3D bulk and in the 2D boundary CFT has been termed the `bulk/boundary unitarity clash' of TMG, NMG and GMG.

There is a distinguished 3D massive gravity called Minimal Massive Gravity (MMG) \cite{Bergshoeff:2014pca}, which evades this bulk/boundary unitarity clash in a region of its parameter space \cite{Arvanitakis:2014xna, Bergshoeff:2019rdb}. It is minimal in the sense that it has only 1 massive mode, like TMG. However, MMG also has a rather unusual property: its field equation, which is 3rd-order in derivatives and contains an extra curvature-squared term compared to TMG, cannot come from the variation of a local action for the metric alone, unlike TMG and NMG/GMG. Hence, the divergence of its field equation (for the metric) does not vanish automatically as a result of the Bianchi identity.  Nevertheless, it still vanishes on-shell and this novel mechanism, by which field equations are only on-shell consistent, is called `third-way consistency', for a review, see \cite{Bergshoeff:2015zga, Deger:2021ojb}. Further examples of such 3D gravities with an even higher number of derivatives are constructed in \cite{Ozkan:2018cxj, Afshar:2019npk, Dedeoglu:2024ies, Dedeoglu:2026ceb}. Although these models lack metric actions, their field equations can be obtained from variation of ``Chern-Simons-like'' actions \cite{Hohm:2012vh, Bergshoeff:2014bia}, whose fields are Dreibein, spin-connection and auxiliary Lorentz vector-valued 1-forms. Since these are 1st-order actions, the total number of fields that appear in them equals the highest number of derivatives in the metric field equation. Hence, for the 3rd-order MMG or TMG, one auxiliary field is enough, whereas for NMG or GMG one needs two. In this approach, an $n$-th-order metric equation is obtained by integrating out $n-1$ fields via their 1st-order equations.  For third-way-consistent gravities, this process involves a linear shift of the spin-connection with an auxiliary field, so that the new spin-connection is torsion-free. In this way, the desired metric equation of motion can be obtained even though a metric action cannot.

The fact that MMG has physically well-defined bulk and boundary descriptions makes it a very important toy model and leads naturally to the question whether other such examples exist within the class of third-way consistent theories. Despite its rather peculiar structure, its supersymmetric extension was recently achieved in \cite{Deger:2022gim, Deger:2023eah}. This construction was based upon a new action principle for MMG, which can also be used to obtain other third-way consistent gravities as follows. As a first step, one writes a Lagrangian in a universal form, given by a sum of two terms:
\begin{align} \label{universal}
\mathcal{L}= \mathcal{L}_0[e] +  \mathcal{L}_{\mathrm{EG}} [e, \varpi]  \, ,
\end{align}
where $\mathcal{L}_0$ is any gravity Lagrangian based on the Dreibein $e$ with a Levi-Civita connection.\,\footnote{For $\mathcal{L}_0$ one can also use the corresponding equivalent ``Chern-Simons-like'' formulation  containing auxiliary fields, as we will do in this paper.} The second term is the so-called exotic Einstein Lagrangian\footnote{In 3D one can obtain Einstein's field equation either from the parity-even Einstein-Hilbert action or from this parity-odd exotic action. These two possible formulations are due to the fact that 3D Einstein gravity with a negative cosmological constant can be described as a Chern-Simons theory \cite{Achucarro:1987vz,Witten:1988hc}, and that the AdS$_3$ isometry group is factorizable as $SO(2,2) \cong SL(2, \mathbb{R}) \times SL(2, \mathbb{R})$, as discussed in \cite{Townsend:2013ela}.} 
\cite{Witten:1988hc}, which shares the Dreibein $e$ with $\mathcal{L}_0$ and has an additional spin-connection $\varpi$:
\begin{align}
\mathcal{L}_{\mathrm{EG}} [e, \varpi]=  \varepsilon^{\mu\nu\rho} \Bigg[\tau e_{\mu}{}^{a} D[\varpi]_\nu e_{\rho a} + \kappa \left(\varpi_{\mu}{}^{a} \partial_{\nu} \varpi_{\rho a} + \frac13 \varepsilon_{abc} \varpi_{\mu}{}^{a} \varpi_{\nu}{}^{b} \varpi_{\rho}{}^{c} \right)\Bigg] \, ,
\end{align}
where $\tau$ and $\kappa$ are non-zero constants. The variation of the Lagrangian $\mathcal{L}$ in \eqref{universal} leads to two field equations. From the Dreibein field equation one solves for $\varpi$ in terms of the Dreibein $e$ and, using this solution in the $\varpi$ field equation, one obtains a third-way consistent metric equation, which is one order in derivatives higher than the field equation obtained from $\mathcal{L}_0[e]$ \cite{Deger:2022gim, Deger:2023eah}.  

With the help of \eqref{universal}, one can construct infinitely many third-way consistent theories with an increasing number of derivatives by considering different $\mathcal{L}_0[e]$. MMG is the first member in this family and corresponds to choosing $\mathcal{L}_0[e]$ as the Einstein-Hilbert Lagrangian with a cosmological constant. Third-way deformations of TMG and NMG were already obtained in \cite{Deger:2023eah} using \eqref{universal}, but they were not studied any further. In this paper, our aim is to initiate an investigation of the properties of these models. To that end, in Section \ref{sec:model} we construct the third-way deformation of GMG, which we call Third-Way Extended General Massive Gravity (3rd-GMG) and which has a 5th-order metric field equation. It reduces to deformations of NMG and TMG, labeled as Third-Way Extended New Massive Gravity (3rd-NMG) and Third-Way Extended Topologically Massive Gravity (3rd-TMG), by setting certain parameter constants to zero. The 3rd-NMG theory again has a 5th-order equation, whereas 3rd-TMG has a 4th-order equation that generalizes the exotic massive 3D gravities EMG and EGMG \cite{Ozkan:2018cxj}. We then linearize these theories around their AdS vacua in Section \ref{sec:lindiag} and show that, at a generic point in their parameter space, the third-way deformations of TMG and GMG/NMG have, respectively, 2 and 3 massive graviton modes with different masses, in addition to 2 massless modes. The graviton masses of 3rd-GMG/NMG are roots of a cubic algebraic equation. While these roots are cumbersome to express in terms of the model parameters, for our analysis it suffices to use formulas for their sum, product and sums of products found by the French mathematician F.~Viète/Vieta (1540-1603). We then study unitarity properties of these theories in Section \ref{sec:unitarity}. It turns out that they all retain the bulk unitarity of the original undeformed models, i.e., they are ghost- and tachyon-free in some regions of the parameter space; however, they can not have boundary unitarity at the same time. At certain points in the parameter spaces of these theories, massive modes become equal or massless,  which results in so-called logarithmic modes \cite{Grumiller:2008qz}, indicating that the putative dual CFT is a logarithmic one \cite{Grumiller:2008es,Grumiller:2013at,Grumiller:2009sn}. To see the appearance of logarithmic modes explicitly, we construct AdS wave solutions for 3rd-GMG in Section \ref{sec:specpoints} and for 3rd-TMG in Appendix~\ref{app:crpt3rdtmg}. Interestingly, at some of these points one or both of the central charges of the dual CFT vanish. We also identify the so-called ``merger points'' of these theories where allowed cosmological constants for the maximally symmetric vacua degenerate. 
We find that at merger points at least one mass eigenvalue becomes zero, i.e.\ the mode becomes so-called ``partially massless'' \cite{Bergshoeff:2009aq,Arvanitakis:2014xna,Hohm:2012vh,Deser:2001us,Arvanitakis:2015yya}, and identify the cases when all mass eigenvalues become zero.
 We conclude with some comments and future directions in Section \ref{sec:outlook}. Our conventions are given in Appendix~\ref{app:conv}.

\section{Third-Way Extended Topologically Massive and General Massive Gravities} \label{sec:model}

In this section, we will introduce the Lagrangian of 3rd-GMG in a 1st-order form, that is convenient for the analysis of the linearized spectrum and unitarity of Sections \ref{sec:lindiag} and \ref{sec:unitarity}. We will show how for generic values of the parameters of 3rd-GMG, its 1st-order field equations can be recast into a single 5th-order equation for the metric, that is third-way consistent. We will end with a discussion of various models that arise from 3rd-GMG, by setting some of its parameters equal to zero. One of these models corresponds to 3rd-TMG and will be paid particular attention to in this paper.

A convenient action for 3rd-GMG can be written in a Chern-Simons-like formulation, using the action principle for third-way consistent gravity models that was proposed in \cite{Deger:2022gim, Deger:2023eah}. The field content of this 3rd-GMG action consists of two SO$(1,2)$ connection one-forms $\omega_{\mu}{}^{a}$ and $\varpi_{\mu}{}^{a}$, as well as the Dreibein $e_{\mu}{}^{a}$ and two other SO$(1,2)$ vector-valued auxiliary one-forms $h_{\mu}{}^{a}$ and $f_{\mu}{}^{a}$. In what follows, we will assume that the Dreibein $e_{\mu}{}^{a}$ is invertible and use it to freely turn curved coordinate indices $\mu$, $\nu$, $\cdots$ into flat SO$(1,2)$ indices $a$, $b$, $\cdots$. The Lagrangian of 3rd-GMG takes the form:
\begin{align}
  \label{eq:L3rdGMG}
  \mathcal{L}_{\mathrm{3rd-GMG}} &= \mathcal{L}_{\mathrm{GMG}} + \varepsilon^{\mu\nu\rho} \Bigg[\tau e_{\mu}{}^{a} D[\varpi]_\nu e_{\rho a} + \kappa \left(\varpi_{\mu}{}^{a} \partial_{\nu} \varpi_{\rho a} + \frac13 \varepsilon_{abc} \varpi_{\mu}{}^{a} \varpi_{\nu}{}^{b} \varpi_{\rho}{}^{c} \right)\Bigg] \,,
\end{align}
where $\mathcal{L}_{\mathrm{GMG}}$ is the following 1st-order Lagrangian of General Massive Gravity (GMG) \cite{Hohm:2012vh,Bergshoeff:2014bia}:\,\footnote{In our conventions, setting $\lambda=\alpha=\beta=\gamma=0$, this GMG Lagrangian reduces to $\sigma e R$, so that the Einstein-Hilbert Lagrangian is recovered for $\sigma=1/2$. Note that in \cite{Deger:2022gim,Deger:2023eah}, the parameter $\sigma$ was fixed to be equal to $1$. In doing so, one still had to allow for the freedom to multiply the Lagrangian with an overall minus sign in the unitarity analysis. Here, we have removed the need for this, by allowing for $\sigma$ to be arbitrary.}
\begin{align}
  \label{eq:LGMG}
   \mathcal{L}_{\mathrm{GMG}} &= \varepsilon^{\mu\nu\rho} \Bigg[ - \sigma e_{\mu}{}^{a} R[\omega]_{\nu\rho a} + \lambda \varepsilon_{abc} e_{\mu}{}^{a} e_{\nu}{}^{b} e_{\rho}{}^{c} + 2 \alpha h_{\mu}{}^{a} D[\omega]_{\nu} e_{\rho a} \nonumber \\ & \qquad - \beta \left(f_{\mu}{}^{a} R[\omega]_{\nu\rho a} + \varepsilon_{abc} e_{\mu}{}^{a} f_{\nu}{}^{b} f_{\rho}{}^{c} \right) + \gamma \left(\omega_{\mu}{}^{a} \partial_{\nu} \omega_{\rho a} + \frac13 \varepsilon_{abc} \omega_{\mu}{}^{a} \omega_{\nu}{}^{b} \omega_{\rho}{}^{c} \right) \Bigg] \,.
\end{align}
Here, $\sigma$, $\lambda$, $\alpha$, $\beta$, $\gamma$, $\tau$ and $\kappa$ are constant parameters. In what follows, unless otherwise stated, we will assume that $\kappa \tau \neq 0$, so that both of the last two terms in \eqref{eq:L3rdGMG} are present. In \eqref{eq:L3rdGMG} and \eqref{eq:LGMG}, the covariant curls $D[\omega]_{[\mu} X_{\nu]}{}^{a}$ and $D[\varpi]_{[\mu} X_{\nu]}{}^{a}$ of an SO$(1,2)$ vector-valued one-form $X_{\mu}{}^{a}$ ($=e_{\mu}{}^{a}$, $h_{\mu}{}^{a}$ or $f_{\mu}{}^{a}$) are defined as:
\begin{align}
  \label{eq:DandR}
  D[\omega]_{[\mu} X_{\nu]}{}^{a} \equiv \partial_{[\mu} X_{\nu]}{}^{a} + \varepsilon^{a}{}_{bc} \omega_{[\mu}{}^{b} X_{\nu]}{}^{c} \,, \qquad \qquad D[\varpi]_{[\mu} X_{\nu]}{}^{a} \equiv \partial_{[\mu} X_{\nu]}{}^{a} + \varepsilon^{a}{}_{bc} \varpi_{[\mu}{}^{b} X_{\nu]}{}^{c} \,.
\end{align}
Furthermore, the curvature $R[\omega]_{\mu\nu}{}^{a}$ is given by:
\begin{align}
  R[\omega]_{\mu\nu}{}^{a} &\equiv 2 \partial_{[\mu} \omega_{\nu]}{}^{a} + \varepsilon^{a}{}_{bc} \omega_{\mu}{}^{b} \omega_{\nu}{}^{c} \,.
\end{align}
We will also often use the curvature $R[\varpi]_{\mu\nu}{}^{a}$ that is defined similarly, by replacing $\omega_{\mu}{}^{a}$ with $\varpi_{\mu}{}^{a}$.

The equations of motion, obtained by varying \eqref{eq:L3rdGMG}, are given by: 
\begin{subequations}
  \label{eq:eoms}
  \begin{alignat}{2}
    \delta h_{\mu}{}^{a}&: \quad & & 2\alpha D[\omega]_{[\mu} e_{\nu]}{}^{a} = 0 \,, \label{eq:eomh} \\
     \delta f_{\mu}{}^{a}&: \quad & & \beta \epsilon^{\mu\nu\rho} \Big(R[\omega]_{\nu\rho}{}^{a} + 2 \varepsilon^{a}{}_{bc} f_{\nu}{}^{b} e_{\rho}{}^{c} \Big) = 0 \,, \label{eq:eomf} \\
     \delta \omega_{\mu}{}^{a}&: \quad & & \epsilon^{\mu\nu\rho} \Big(-2 \sigma D[\omega]_{\nu} e_{\rho}{}^{a} + 2 \alpha \varepsilon^{a}{}_{bc} h_{\nu}{}^{b} e_{\rho}{}^{c} - 2 \beta D[\omega]_{\nu} f_{\rho}{}^{a} + \gamma R[\omega]_{\nu\rho}{}^{a} \Big) = 0 \,, \label{eq:eomomega} \\
     \delta e_{\mu}{}^{a}&: \quad & & \epsilon^{\mu\nu\rho} \Big(\sigma R[\omega]_{\nu\rho}{}^{a} - 3 \lambda \varepsilon^{a}{}_{bc} e_{\nu}{}^{b} e_{\rho}{}^{c} - 2 \alpha D[\omega]_{\nu} h_{\rho}{}^{a} + \beta \varepsilon^{a}{}_{bc} f_{\nu}{}^{b} f_{\rho}{}^{c}  - 2 \tau D[\varpi]_{\nu} e_{\rho}{}^{a} \Big) = 0 \,, \label{eq:eome} \\
     \delta \varpi_{\mu}{}^{a}&: \quad & & \epsilon^{\mu\nu\rho} \Big( \tau \varepsilon^{a}{}_{bc} e_{\nu}{}^{b} e_{\rho}{}^{c} + \kappa R[\varpi]_{\nu\rho}{}^{a} \Big) = 0 \,. \label{eq:eomvarpi}
\end{alignat}
\end{subequations}
These five 1st-order equations of motion can be rewritten as a single 5th-order partial differential equation for the metric field $g_{\mu\nu} = e_{\mu}{}^{a} e_{\nu a}$ alone. This is done by solving the first four equations \eqref{eq:eomh}--\eqref{eq:eome} iteratively, allowing one to express the fields $\omega_{\mu}{}^{a}$, $f_{\mu}{}^{a}$, $h_{\mu}{}^{a}$ and $\varpi_{\mu}{}^{a}$ in terms of (derivatives of) the Dreibein/metric. Plugging these expressions into the last equation \eqref{eq:eomvarpi} then gives the promised 5th-order metric field equation.

Let us now explicitly go through the steps that are needed to obtain this equation for the metric. We initially assume that $\sigma$, $\lambda$, $\alpha$, $\beta$, $\gamma$, $\kappa$ and $\tau$ are all non-zero and leave a discussion of special cases in which some of these parameters vanish to the end of this section. We first note that the equation of motion \eqref{eq:eomh} of $h_{\mu}{}^{a}$ says that $\omega_{\mu}{}^{a}$ is given by the usual torsionless Levi-Civita spin-connection:
\begin{align}
  \label{eq:LComega}
  \omega_{\mu}{}^{a} &= \varepsilon^{abc} e_{b}{}^{\nu} \partial_{[\mu} e_{\nu]c} - \frac12 \varepsilon^{abc} e_{\mu d} e_{b}{}^{\nu} e_{c}{}^{\rho} \partial_{[\nu} e_{\rho]}{}^{d} \,.
\end{align}
From now on, we will interpret $\omega_{\mu}{}^{a}$ as this Levi-Civita spin-connection, wherever it appears in \eqref{eq:eomf}, \eqref{eq:eomomega} and \eqref{eq:eome}. In a second step, one solves the field $f_{\mu}{}^{a}$ from its own equation of motion \eqref{eq:eomf}, yielding:
\begin{align}
  \label{eq:solf}
  f_{\mu}{}^{a} &= - S_{\mu}{}^{a} \,, 
\end{align}
where $ S_{\mu\nu}$ is the Schouten tensor:
\begin{align}
S_{\mu \nu} \equiv R_{\mu\nu} - \frac14 g_{\mu\nu} R \,.
\end{align}
Using this solution for $f_{\mu}{}^{a}$ in the equation of motion \eqref{eq:eomomega} of $\omega_{\mu}{}^{a}$, the latter reduces to:
\begin{align}
  \label{eq:eomomega2}
  2 \alpha \epsilon^{\mu\nu\rho} \epsilon_{\kappa\lambda\rho} e_{a}{}^{\kappa} e_{b}{}^{\lambda} h_{\nu}{}^{b} + 2 \beta C^{\mu}{}_{a} + 2 \gamma G^{\mu}{}_{a} = 0 \,.
\end{align}
Here, the Cotton tensor $C_{\mu\nu}$ is defined as:
\begin{align}
  \label{eq:defCotton}
  C_{\mu\nu} \equiv \epsilon_{\mu}{}^{\rho\sigma} \nabla_{\rho} S_{\sigma\nu} \,,
\end{align}
where $\nabla_{\mu}$ denotes the covariant derivative with respect to the Levi-Civita connection. From \eqref{eq:eomomega2}, the following solution for $h_{\mu}{}^{a}$ is obtained (assuming $\alpha \neq 0$):
\begin{align}
  \label{eq:solh}
  h_{\mu}{}^{a} = - \frac{\beta}{\alpha} C_{\mu}{}^{a} - \frac{\gamma}{\alpha} S_{\mu}{}^{a} \,. 
\end{align}
After substituting the solutions \eqref{eq:solf} and \eqref{eq:solh} for $f_{\mu}{}^{a}$ and $h_{\mu}{}^{a}$, the equation of motion \eqref{eq:eome} of $e_{\mu}{}^{a}$ becomes
\begin{align}
  \label{eq:eome2}
  \mathbb{G}^{\mu}{}_{a} + \tau \epsilon^{\mu\nu\rho} D[\varpi]_{\nu} e_{\rho a} = 0 \,,
\end{align}
where $\mathbb{G}_{\mu\nu}$ is the following tensor, constructed out of the metric and its derivatives up to order four:
\begin{align}
  \label{eq:defbbG}
  \mathbb{G}_{\mu\nu} &= - \sigma G_{\mu\nu} - 3 \lambda g_{\mu\nu} - \gamma C_{\mu\nu} - \beta \epsilon_{\mu}{}^{\rho\sigma} \nabla_{\rho} C_{\sigma \nu}  \nonumber \\
                         & \qquad + \frac{\beta}{2} \left[g_{\mu\nu} \left(S_{\rho}{}^{\rho} S_{\sigma}{}^{\sigma} - S^{\rho\sigma} S_{\rho\sigma} \right) + 2 \left(S_{\mu}{}^{\rho} S_{\rho\nu} - S_{\mu \nu} S_{\rho}{}^{\rho} \right)  \right] \,.
\end{align}
The tensor $\mathbb{G}_{\mu\nu}$ is symmetric, as is seen by combining the symmetry, tracelessness, and covariant conservation of $C_{\mu\nu}$ with a Schouten identity to get that:
\begin{align}
  \epsilon_{[\mu}{}^{\rho\sigma} \nabla_{|\rho} C_{\sigma|\nu]} = 0 \,.
\end{align}
One easily checks that $\mathbb{G}_{\mu\nu}$ is also covariantly conserved:
\begin{align}
  \label{eq:consbbG}
  \nabla^{\nu} \mathbb{G}_{\nu\mu} = 0 \,.
\end{align}
Equation \eqref{eq:eome2} can be used to solve for $\varpi_{\mu}{}^{a}$. It is found that $\varpi_{\mu}{}^{a}$ is the following torsionful SO$(1,2)$ connection: 
\begin{align}
  \label{eq:solvarpi}
  \varpi_{\mu}{}^{a} &= \omega_{\mu}{}^{a} - \frac{1}{\tau} \mathbb{S}^{a}{}_{\mu} \,,
\end{align}
where $\omega_{\mu}{}^{a}$ is the Levi-Civita spin-connection \eqref{eq:LComega} and the tensor $\mathbb{S}_{\mu\nu}$ is given by:
\begin{align}
  \label{eq:solK}
\mathbb{S}_{\mu\nu} = \mathbb{G}_{\mu\nu} - \frac12 g_{\mu\nu} \mathbb{G}_{\rho}{}^{\rho} \,.
\end{align}
Finally, using the solution \eqref{eq:solvarpi} for $\varpi_{\mu}{}^{a}$ in equation \eqref{eq:eomvarpi}, one arrives at the field equation of 3rd-GMG:
\begin{align}
  \label{eq:eomg}
  G_{\mu\nu} - \frac{\tau}{\kappa} g_{\mu\nu}  = \frac{1}{\tau} \mathbb{C}_{\mu\nu} - \frac{1}{2 \tau^2} \epsilon_{\mu\alpha\beta} \epsilon_{\nu\kappa\lambda} \mathbb{S}^{\alpha\kappa} \mathbb{S}^{\beta\lambda} \,.
\end{align}
Here, the tensor $\mathbb{C}_{\mu\nu}$ is defined as follows:
\begin{align}
  \label{eq:defbbC}
  \mathbb{C}_{\mu\nu} &= \epsilon_{\mu}{}^{\rho\sigma} \nabla_{\rho} \mathbb{S}_{\sigma\nu} \,,
\end{align}
and is constructed from the metric and its derivatives up to order five. Furthermore, it is traceless, and by using a Schouten identity and \eqref{eq:consbbG}, one sees that it is also symmetric. It is, however, not covariantly conserved; rather, one has:
\begin{align}
  \label{eq:divbbC}
  \nabla^\mu \mathbb{C}_{\mu\nu} = \epsilon_{\nu}{}^{\rho\sigma} R_{\rho}{}^{\tau} \mathbb{S}_{\sigma\tau} \,.
\end{align}

By iteratively solving the 1st-order equations \eqref{eq:eoms}, one thus indeed ends up with the 5th-order equation of 3rd-GMG  \eqref{eq:eomg} for just the metric.\,\footnote{Another third-way consistent metric field equation that contains derivatives of up to 5th order has recently been obtained and studied in \cite{Dedeoglu:2026ceb}. It can be obtained from our model by setting $\gamma = 0$ and $\theta = 0$, with $\theta$ defined in \eqref{eq:theta}.} Interestingly, it is not possible to write down an action in terms of only the metric field, whose variation immediately yields this 5th-order equation. If such an action would exist, the covariant divergences of both sides of \eqref{eq:eomg} would be identically equal as a consequence of diffeomorphism invariance of the action. While the covariant divergence of the left-hand side of \eqref{eq:eomg} vanishes identically by virtue of Bianchi identities, this is not the case for the right-hand side. Indeed, contracting the right-hand side of \eqref{eq:eomg} with $\nabla^\mu$, one finds:
\begin{align}
  \label{eq:divrhs}
  \frac{1}{\tau} \epsilon_{\nu}{}^{\rho\sigma} R_{\rho}{}^{\tau} \mathbb{S}_{\sigma\tau} - \frac{1}{\tau^2} \epsilon_{\nu\rho\sigma} \mathbb{C}^{\rho\tau} \mathbb{S}^{\sigma}{}_{\tau} \,,
\end{align}
and this is not identically zero. It is, however, zero on-shell, as is seen by eliminating $\mathbb{C}_{\mu\nu}$ using the result obtained from solving equation \eqref{eq:eomg} for it. This phenomenon, whereby consistency of a field equation with Bianchi identities holds only on-shell, was first observed in the context of Minimal Massive Gravity (MMG) \cite{Bergshoeff:2014pca,Arvanitakis:2014xna,Arvanitakis:2014yja} and has been called `third-way consistency' in \cite{Bergshoeff:2015zga,Arvanitakis:2015oga}.

The Lagrangian \eqref{eq:L3rdGMG} reduces to that of well-known three-dimensional higher-derivative gravity theories when some of its parameters vanish. In particular, when $\tau = 0 = \kappa$, it reduces to the Lagrangian \eqref{eq:LGMG} of GMG, whose four-derivative equation of motion
\begin{align}
  \label{eq:eomgGMG}
  \mathbb{G}_{\mu\nu} = 0 \,,
\end{align}
is retrieved by setting $\tau = 0$ in \eqref{eq:eome2}. Although we derived this equation of motion above from the Lagrangian \eqref{eq:LGMG} for the fields $e_{\mu}{}^{a}$, $h_{\mu}{}^{a}$, $f_{\mu}{}^{a}$ and $\omega_{\mu}{}^{a}$, the fact \eqref{eq:consbbG} that $\mathbb{G}_{\mu\nu}$ is identically covariantly conserved indicates that it can also be derived from a Lagrangian for the metric alone \cite{Bergshoeff:2009hq,Bergshoeff:2009aq}. This Lagrangian is given by the sum of an Einstein-Hilbert term, a cosmological constant parameter term, a Chern-Simons term for the Levi-Civita connection, and a particular curvature-squared contribution. The comparison of \eqref{eq:eomgGMG} with the original GMG literature \cite{Bergshoeff:2009hq,Bergshoeff:2009aq} is made easier by noting that, with the definitions \cite{Tekin:2015rha}\,\footnote{Note that the tensor $K_{\mu\nu}$ differs from that in \cite{Bergshoeff:2009hq} by a factor of $1/2$. Furthermore, the tensor $J_{\mu\nu}$ is the negative of that defined in \cite{Tekin:2015rha}. For our choice of sign, the definition of $J_{\mu\nu}$ agrees with that given in \cite{Deger:2023eah} and \cite{Bergshoeff:2014pca}.} 
\begin{subequations}
  \label{eq:defHJK}
\begin{align}
  H_{\mu\nu} &\equiv \epsilon_{\mu}{}^{\rho\sigma} \nabla_{\rho} C_{\sigma\nu} = \Box S_{\mu\nu} - \nabla_{\mu} \nabla_{\nu} S_{\rho}{}^{\rho} - 3 S_{\mu}{}^{\rho} S_{\rho\nu} + g_{\mu\nu} S^{\rho\sigma} S_{\rho\sigma} \,, \label{eq:defH} \\
  J_{\mu\nu} &\equiv - \frac12 \epsilon_{\mu\alpha\beta} \epsilon_{\nu\gamma\delta} S^{\alpha\gamma} S^{\beta\delta} = S_{\mu}{}^{\rho} S_{\rho\nu} - S_{\mu\nu} S_{\rho}{}^{\rho} - \frac12 g_{\mu\nu} \left(S^{\rho\sigma} S_{\rho\sigma} - S_{\rho}{}^{\rho} S_{\sigma}{}^{\sigma} \right) \,, \label{eq:defJ} \\
  K_{\mu\nu} &\equiv H_{\mu\nu} - J_{\mu\nu} = \Box S_{\mu\nu} - \nabla_{\mu} \nabla_{\nu} S_{\rho}{}^{\rho} + S_{\mu\nu} S_{\rho}{}^{\rho} - 4 S_{\mu}{}^{\rho} S_{\rho\nu} + \frac12 g_{\mu\nu} \left( 3 S^{\rho\sigma} S_{\rho\sigma} - S_{\rho}{}^{\rho} S_{\sigma}{}^{\sigma} \right) \,, \label{eq:defK}
\end{align}
\end{subequations}
the GMG equation of motion \eqref{eq:eomgGMG} can be rewritten in the more conventional form
\begin{align}
  \label{eq:eomgGMG2}
    \sigma G_{\mu\nu} + 3 \lambda g_{\mu\nu} + \gamma C_{\mu\nu} + \beta  K_{\mu\nu} = 0 \,.
\end{align}
The tensor $K_{\mu\nu}$ is obtained by varying the curvature-squared contribution in the GMG Lagrangian for the metric, while the Cotton tensor $C_{\mu\nu}$ follows from variation of the Chern-Simons term for the Levi-Civita connection. The special cases $\beta=0$, resp. $\gamma=0$, correspond to Topologically Massive Gravity (TMG), which is 3rd order in derivatives, and New Massive Gravity (NMG), which contains derivatives of the metric field of up to order four.

When $\alpha=0$, $\beta=0$ and $\gamma=0$, but $\tau$ and $\kappa$ are both non-zero, the Lagrangian \eqref{eq:L3rdGMG} corresponds to that of MMG. Its metric equation of motion contains up to three derivatives of the metric and is explicitly given by
\begin{align}
  \label{eq:eomgMMG}
  \left(1 - \frac32 \frac{\lambda \sigma}{\tau^2} \right) G_{\mu\nu} - \left(\frac{\tau}{\kappa} + \frac94 \frac{\lambda^2}{\tau^2}\right) g_{\mu\nu} + \frac{\sigma}{\tau} C_{\mu\nu} = \frac{\sigma^2}{\tau^2} J_{\mu\nu} \,,
\end{align}
as is seen by setting $\beta=\gamma=0$ in \eqref{eq:eomg}. Since the left-hand side of this equation corresponds to the equation of motion tensor of TMG, MMG is often viewed as a (one-parameter) deformation of the three-derivative TMG theory. From the point of view of the Lagrangian \eqref{eq:L3rdGMG} with $\alpha = \beta = \gamma = 0$, it can, however, also be viewed as a two-parameter deformation (with the parameters $\tau$ and $\kappa$) of the two-derivative Einstein gravity theory with a cosmological constant parameter.  

A similar remark can be made when only the parameter $\beta=0$. In this case, \eqref{eq:LGMG} reduces to a 1st-order formulation of the Lagrangian of TMG. The theory described by \eqref{eq:L3rdGMG} can thus be regarded as a deformation of TMG with two parameters $\kappa$ and $\tau$. Setting $\beta=0$ in \eqref{eq:eomg} and using the definitions \eqref{eq:defHJK}, one finds that the metric equation of motion, which contains up to four derivatives of the metric field, can be written as:
\begin{align}
  \label{eq:eomgEMGMG}
 & \left(1 - \frac32 \frac{\lambda \sigma}{\tau^2} \right) G_{\mu\nu} - \left(\frac{\tau}{\kappa} + \frac94 \frac{\lambda^2}{\tau^2}\right) g_{\mu\nu} + \left(\frac{\sigma}{\tau} - \frac32 \frac{\lambda \gamma}{\tau^2}\right) C_{\mu\nu} + \frac{\gamma}{\tau} K_{\mu\nu} \nonumber \\ & \qquad \qquad = \left( \frac{\sigma^2}{\tau^2} - \frac{\gamma}{\tau}\right) J_{\mu\nu} - \frac{\gamma\sigma}{\tau^2} \epsilon_{\mu\alpha\beta} \epsilon_{\nu\kappa\lambda} S^{\alpha\kappa} C^{\beta\lambda} - \frac{\gamma^2}{2\tau^2} \epsilon_{\mu\alpha\beta} \epsilon_{\nu\kappa\lambda} C^{\alpha\kappa} C^{\beta\lambda} \,.
\end{align}
Since the left-hand side of this equation constitutes the equation of motion tensor of GMG, one can alternatively view this $\beta=0$ case as a deformation of the four-derivative GMG theory. This deformation is third-way consistent, since the divergence of the right-hand side of \eqref{eq:eomgEMGMG} only vanishes on-shell. 

The theory with $\beta=0$ was called Exotic More General Massive Gravity (EMGMG) in \cite{Deger:2023eah}, since it corresponds to a deformation of Exotic General Massive Gravity (EGMG) \cite{Ozkan:2018cxj}.\footnote{The metric field equation of EGMG is obtained by setting $\sigma=0$ in \eqref{eq:eomgEMGMG}. If one further also sets $\lambda = 0$, one obtains the metric field equation of `Exotic Massive Gravity' (EMG) \cite{Ozkan:2018cxj}. 
The MMG case is recovered from \eqref{eq:eomgEMGMG} for $\gamma = 0$.
} However, in this paper we will refer to it as Third-Way Extended Topologically Massive Gravity (3rd-TMG), since we prefer the two-parameter Lagrangian deformation point of view. In what follows, we will pay particular attention to this model, since its four-derivative metric field equation is analytically more tractable than the five-derivative one of the full theory described by the Lagrangian \eqref{eq:L3rdGMG}. The case where only the parameter $\gamma = 0$ in the 3rd-GMG Lagrangian \eqref{eq:L3rdGMG} leads to a two-parameter deformation (with parameters $\kappa$ and $\tau$) of NMG, that we call Third-Way Extended New Massive Gravity (3rd-NMG). Like the full 3rd-GMG model, its metric field equation is of fifth order in derivatives. This concludes our discussion of known 3D massive gravity theories that result as special cases of 3rd-GMG. We have summarized these cases and the 3rd-GMG parameters that one needs to set to zero to obtain them in Table \ref{tab:table1}.
\begin{table}[t]
  \centering
  \setlength{\tabcolsep}{10pt}
  \begin{tabular}{cccc}
    \toprule
    Special case & Vanishing parameters & Order of derivatives & Pert. unitarity?\\ \midrule
    cosmological Einstein & $\tau = \kappa = \alpha = \beta = \gamma = 0$ & 2 & Yes \\
    TMG (\cite{Deser:1982vy, Deser:1981wh}) & $\tau = \kappa = \beta = 0$ & 3 & Yes \\ 
    GMG (\cite{Bergshoeff:2009hq,Bergshoeff:2009aq}) & $\tau = \kappa = 0$ & 4 & Yes \\ 
    NMG (\cite{Bergshoeff:2009hq,Bergshoeff:2009aq}) & $\tau = \kappa = \gamma = 0$ & 4 & Yes \\ 
    MMG (\cite{Bergshoeff:2014pca}) & $\alpha = \beta = \gamma = 0$ & 3 & Yes \\ 
    EGMG (\cite{Ozkan:2018cxj}) & $\beta = \sigma = 0$ & 4 & No \\ 
    EMG (\cite{Ozkan:2018cxj}) & $\beta = \sigma = \lambda = 0$ & 4 & No\\
    3rd-TMG (\cite{Deger:2023eah}) & $\beta = 0$ & 4 & Yes \\ 
    3rd-NMG (\cite{Deger:2023eah}) & $\gamma = 0$ & 5 & Yes \\ 
     \bottomrule
  \end{tabular}
  \caption{Special 3D massive gravity theories (in the first column) that are obtained by setting the 3rd-GMG parameters, specified in the second column, equal to zero. The last two columns indicate the maximum order of derivatives that appear in the theory and whether it can be perturbatively unitary or not. The last two entries, namely 3rd-TMG and 3rd-NMG, were constructed in \cite{Deger:2023eah}, but their unitarity properties were not yet studied in \cite{Deger:2023eah} and will be addressed in this paper. Only cosmological Einstein and its 3rd-way deformation MMG can also satisfy non-perturbative unitarity, as we will show.} \label{tab:table1}
\end{table}

Let us end this section by mentioning that it is also possible to write the 3rd-GMG Lagrangian \eqref{eq:L3rdGMG} in terms of only one SO$(1,2)$ connection one-form, instead of two. This is done by performing the field redefinition
\begin{align}
  \label{eq:varpiredef}
  \varpi_{\mu}{}^{a} &= \omega_{\mu}{}^{a} + k_{\mu}{}^{a} \,,
\end{align}
in \eqref{eq:L3rdGMG}. This gives rise to the following alternative 3rd-GMG Lagrangian
\begin{align}
  \label{eq:L3rdGMGalt}
  \tilde{\mathcal{L}}_{\mathrm{3rd-GMG}} &= \varepsilon^{\mu\nu\rho} \Bigg[ - \sigma e_{\mu}{}^{a} R[\omega]_{\nu\rho a} + \lambda \varepsilon_{abc} e_{\mu}{}^{a} e_{\nu}{}^{b} e_{\rho}{}^{c} - \beta \left(f_{\mu}{}^{a} R[\omega]_{\nu\rho a} + \varepsilon_{abc} e_{\mu}{}^{a} f_{\nu}{}^{b} f_{\rho}{}^{c} \right) \nonumber \\ & \qquad + 2 \alpha h_{\mu}{}^{a} D[\omega]_{\nu} e_{\rho a} + \left(\gamma + \kappa\right) \left(\omega_{\mu}{}^{a} \partial_{\nu} \omega_{\rho a} + \frac13 \varepsilon_{abc} \omega_{\mu}{}^{a} \omega_{\nu}{}^{b} \omega_{\rho}{}^{c} \right) + \tau e_{\mu}{}^{a} D[\omega]_\nu e_{\rho a} \nonumber \\ & \qquad  + \tau \varepsilon_{abc} k_{\mu}{}^{a} e_{\nu}{}^{b} e_{\rho}{}^{c} + \kappa k_{\mu}{}^{a} D[\omega]_{\nu} k_{\rho a} + \kappa k_{\mu}{}^{a} R[\omega]_{\nu\rho a}  + \frac{\kappa}{3} \varepsilon_{abc} k_{\mu}{}^{a} k_{\nu}{}^{b} k_{\rho}{}^{c} \Bigg] \,.
\end{align}
In this Lagrangian, only $\omega_{\mu}{}^{a}$ corresponds to an SO$(1,2)$ connection; all other fields are SO$(1,2)$ vector-valued. Note that the equation of motion for $h_{\mu}{}^{a}$ still implies that $\omega_{\mu}{}^{a}$ is the torsionless Levi-Civita spin-connection \eqref{eq:LComega}, when going on-shell. This form of the 3rd-GMG Lagrangian will prove to be useful in Section \ref{sec:unitarity}, where we will analyze whether the 3rd-TMG and 3rd-GMG models can be unitary in a perturbative and non-perturbative sense. In particular, as argued in \cite{Bergshoeff:2019rdb}, rewriting the Lagrangian in this way gives an easy way to compute the central charges of the putative conformal field theory duals of the 3rd-TMG and 3rd-GMG models.

\section{Linearization and diagonalization around maximally symmetric vacua} \label{sec:lindiag}

Third-Way Extended General Massive Gravity admits maximally symmetric vacua with cosmological constant $\Lambda$ (i.e., vacua for which $G_{\mu\nu} = - \Lambda\, g_{\mu\nu}$), see Subsection \ref{ssec:mergerpoints} for more details.
In this section, we will study the linearization of the 3rd-GMG Lagrangian \eqref{eq:L3rdGMG} around such vacua, specifically focusing on AdS vacua. This will allow us to determine the range of parameters for which the 3rd-GMG Lagrangian \eqref{eq:L3rdGMG} describes the propagation of ghost- and tachyon-free modes.

Evaluating \eqref{eq:eomg} at a maximally symmetric vacuum shows that the cosmological constant $\Lambda$ is related to the parameters of the 3rd-GMG Lagrangian via the following quartic equation
\begin{align}
  \label{eq:Lambda}
  \theta^2 + \Lambda + \frac{\tau}{\kappa} = 0 \,, 
\end{align}
where
\begin{align}
  \label{eq:theta}
  \theta \equiv \frac{1}{2\tau} \left(\frac{\beta}{4} \Lambda^2 + \sigma \Lambda - 3 \lambda \right) \,.
\end{align}
 In the case of 3rd-TMG ($\beta = 0$), this simplifies to the following quadratic equation
\begin{align}
  \label{eq:Lambda2}
  \tilde{\theta}^2 + \Lambda + \frac{\tau}{\kappa} = 0 \,, 
\end{align}
with
\begin{align}
  \label{eq:tildetheta}
\tilde{\theta} \equiv \frac{1}{2\tau} \left(\sigma \Lambda - 3 \lambda \right) \,.
\end{align}
In what follows, we will denote the background value of a field $X$ at a maximally symmetric vacuum with cosmological constant $\Lambda$ by $\mathring{X}$. To perform the linearization, we write every field that appears in \eqref{eq:L3rdGMG} as a sum of its background value and a fluctuation:
\begin{alignat}{3}
  \label{eq:linans}
  e_{\mu}{}^{a} &= \mathring{e}_{\mu}{}^{a} + \tte_{\mu}{}^{a} \,, \qquad \qquad & \omega_{\mu}{}^{a} &= \mathring{\omega}_{\mu}{}^{a} + \ttw_{\mu}{}^{a} \,, \qquad \qquad & h_{\mu}{}^{a} &= \mathring{h}_{\mu}{}^{a} + \tth_{\mu}{}^{a} \,, \nonumber \\
  f_{\mu}{}^{a} &= \mathring{f}_{\mu}{}^{a} + \ttf_{\mu}{}^{a} \,, \qquad \qquad & \varpi_{\mu}{}^{a} &= \mathring{\varpi}_{\mu}{}^{a} + \ttv_{\mu}{}^{a} \,.
\end{alignat}

Plugging this linearization Ansatz into \eqref{eq:L3rdGMG}, one finds that the terms linear in the fluctuations $\tte_{\mu}{}^{a}$, $\ttw_{\mu}{}^{a}$, $\tth_{\mu}{}^{a}$, $\ttf_{\mu}{}^{a}$ and $\ttv_{\mu}{}^{a}$ vanish due to the fact that the background values $\mathring{e}_{\mu}{}^{a}$, $\mathring{\omega}_{\mu}{}^{a}$, $\mathring{h}_{\mu}{}^{a}$, $\mathring{f}_{\mu}{}^{a}$ and $\mathring{\varpi}_{\mu}{}^{a}$ satisfy the equations of motion \eqref{eq:eoms}. The linearized Lagrangian consists of terms quadratic in the fluctuation fields. Explicitly, one finds that it is given by:
\begin{align}
  \label{eq:L3rdGMGlin}
  \mathcal{L}_{\mathrm{3rd-GMG}}^{\mathrm{lin}} &= \varepsilon^{\mu\nu\rho} \Big[ -2 \sigma \tte_{\mu}{}^{a} D[\mathring{\omega}]_{\nu} \ttw_{\rho a}  + 2 \alpha \tth_{\mu}{}^{a} D[\mathring{\omega}]_\nu \tte_{\rho a} - 2 \beta \ttf_{\mu}{}^{a} D[\mathring{\omega}]_{\nu} \ttw_{\rho a} + \gamma \ttw_{\mu}{}^{a} D[\mathring{\omega}]_{\nu} \ttw_{\rho a} \nonumber \\ & \qquad + \tau \tte_{\mu}{}^{a} D[\mathring{\omega}]_{\nu} \tte_{\rho a} + \kappa \ttv_{\mu}{}^{a} D[\mathring{\omega}]_{\nu} \ttv_{\rho a} \Big] + \varepsilon^{\mu\nu\rho} \varepsilon_{abc} \mathring{e}_{\mu}{}^{a} \Big[\Big(-\sigma + \frac{\beta}{2} \Lambda \Big) \ttw_{\nu}{}^{b} \ttw_{\rho}{}^{c} \nonumber \\ & \qquad + \left(3 \lambda + \tau \theta \right) \tte_{\nu}{}^{b} \tte_{\rho}{}^{c} - \gamma \Lambda \ttw_{\nu}{}^{b} \tte_{\rho}{}^{c} + 2 \alpha \tth_{\nu}{}^{b} \ttw_{\rho}{}^{c} - \beta \ttf_{\nu}{}^{b} \ttf_{\rho}{}^{c} + \beta \Lambda \tte_{\nu}{}^{b} \ttf_{\rho}{}^{c} \nonumber \\ & \qquad + 2 \tau \ttv_{\nu}{}^{b} \tte_{\rho}{}^{c} + \kappa \theta \ttv_{\nu}{}^{b} \ttv_{\rho}{}^{c} \Big] \,.
\end{align}
In deriving this expression, we used that the background values of $f_{\mu}{}^{a}$, $h_{\mu}{}^{a}$ and $\varpi_{\mu}{}^{a}$ are given by
\begin{align}
  \label{eq:backgroundfhk}
  \mathring{f}_{\mu}{}^{a} &= - \frac{\Lambda}{2} \mathring{e}_{\mu}{}^{a} \,, \qquad \qquad \mathring{h}_{\mu}{}^{a} = - \frac{\gamma}{2 \alpha} \Lambda \mathring{e}_{\mu}{}^{a} \,, \qquad \qquad \mathring{\varpi}_{\mu}{}^{a} = \mathring{\omega}_{\mu}{}^{a} + \theta \mathring{e}_{\mu}{}^{a} \,.
\end{align}
This Lagrangian can be written more compactly by collecting all fluctuations in a column vector $X_{\mu}{}^{a}$ as follows:
\begin{align}
  X_{\mu}{}^{a} &= \left(\tte_{\mu}{}^{a} \ \ \ttw_{\mu}{}^{a} \ \ \tth_{\mu}{}^{a}  \ \ \ttv_{\mu}{}^{a} \ \ \ttf_{\mu}{}^{a} \right)^T \,.
\end{align}
In terms of $X_{\mu}{}^{a}$, \eqref{eq:L3rdGMGlin} can be rewritten as
\begin{align}
  \label{eq:L3rdGMGlin2}
  \mathcal{L}_{\mathrm{3rd-GMG}}^{\mathrm{lin}} &= \varepsilon^{\mu\nu\rho} \big(X_{\mu}{}^{a}\big)^T \mathcal{K} D[\mathring{\omega}]_{\nu} X_{\rho a} + \varepsilon^{\mu\nu\rho} \varepsilon_{abc} \mathring{e}_{\mu}{}^{a} \big(X_{\nu}{}^{b}\big)^T M X_{\rho}{}^{c} \,,
\end{align}
where the matrices $\mathcal{K}$ and $M$ are given by
\begin{align}
  \label{eq:KM3rdGMG}
  \mathcal{K} &= \begin{pmatrix} \tau & -\sigma & \alpha & 0 & 0 \\ -\sigma & \gamma & 0 & 0 & -\beta \\ \alpha & 0 & 0 & 0 & 0 \\ 0 & 0 & 0 & \kappa & 0 \\ 0 & -\beta & 0 & 0 & 0 \end{pmatrix} \,, \qquad \qquad M = \begin{pmatrix} 3 \lambda + \tau \theta & -\gamma \frac{\Lambda}{2} & 0 & \tau & \beta \frac{\Lambda}{2} \\ -\gamma \frac{\Lambda}{2} & - \sigma + \beta \frac{\Lambda}{2} & \alpha & 0 & 0 \\ 0 & \alpha & 0 & 0 & 0 \\ \tau & 0 & 0 & \kappa \theta & 0\\ \beta \frac{\Lambda}{2} & 0 & 0 & 0 & -\beta \end{pmatrix} \,.
\end{align}
The linearized equation of motion then reads
\begin{align}
  \varepsilon^{\mu\nu\rho} \left( D[\mathring{\omega}]_{\nu} X_{\rho a} + \varepsilon_{abc} \mathring{e}_{\nu}{}^{b} \mathcal{M} X_{\rho}{}^{c} \right) = 0 \,, 
\end{align}
where the mass matrix $\mathcal{M}$ is explicitly given by:
\begin{align}
  \label{eq:massmat3rdGMG}
  \mathcal{M} = \mathcal{K}^{-1} M = \begin{pmatrix} 0 & 1 & 0 & 0 & 0 \\ -\frac{\Lambda}{2} & 0 & 0 & 0 & 1 \\ \frac12 \alpha^{-1} \left(3\lambda + \frac{\beta}{4} \Lambda^2\right) & - \alpha^{-1} \left(\frac{\gamma}{2} \Lambda + \tau \right) & 0 & \alpha^{-1} \tau & \alpha^{-1} \left(\sigma + \frac{\beta}{2} \Lambda\right) \\ \kappa^{-1} \tau & 0 & 0 & \theta & 0 \\ 0 & -\frac{\Lambda}{2} & - \alpha \beta^{-1} & 0 & \gamma \beta^{-1}  \end{pmatrix} \,.
\end{align}

The linearized Lagrangian of 3rd-TMG is found by setting $\beta=0$ in \eqref{eq:L3rdGMGlin}. The terms involving $\ttf_{\mu}{}^{a}$ then drop out of \eqref{eq:L3rdGMGlin}. To rewrite the resulting Lagrangian in a similar compact form as \eqref{eq:L3rdGMGlin2}, we collect the remaining four fluctuation fields in the column vector
\begin{align}
  Y_{\mu}{}^{a} &= \left(\tte_{\mu}{}^{a} \ \ \ttw_{\mu}{}^{a} \ \ \tth_{\mu}{}^{a} \ \ \ttv_{\mu}{}^{a} \right)^T \,.
\end{align}
The linearized 3rd-TMG Lagrangian can then be written as
\begin{align}
  \label{eq:LEMGMGlin}
  \mathcal{L}_{\mathrm{3rd-TMG}}^{\mathrm{lin}} &= \varepsilon^{\mu\nu\rho} \big(Y_{\mu}{}^{a}\big)^T \tilde{\mathcal{K}} D[\mathring{\omega}]_{\nu} Y_{\rho a} + \varepsilon^{\mu\nu\rho} \varepsilon_{abc} \mathring{e}_{\mu}{}^{a} \big(Y_{\nu}{}^{b}\big)^T \tilde{M} Y_{\rho}{}^{c} \,,
\end{align}
where the matrices $\tilde{\mathcal{K}}$ and $\tilde{M}$ are obtained from $\mathcal{K}$ and $M$, given in \eqref{eq:KM3rdGMG}, by replacing $\theta$ by $\tilde{\theta}$ and deleting the last row and column. The mass matrix $\tilde{\mathcal{M}} = \tilde{\mathcal{K}}^{-1} \tilde{M}$ that appears in the linearized equation of motion
\begin{align}
  \varepsilon^{\mu\nu\rho} \left( D[\mathring{\omega}]_{\nu} Y_{\rho a} + \varepsilon_{abc} \mathring{e}_{\nu}{}^{b} \tilde{\mathcal{M}} Y_{\rho}{}^{c} \right) = 0 \,, 
\end{align}
is then given by
\begin{align}
  \label{eq:massmatEMGMG}
  \tilde{\mathcal{M}} &= \begin{pmatrix} 0 & 1 & 0 & 0 \\ -\frac{\Lambda}{2} & 0 & \alpha \gamma^{-1} & 0 \\ \frac32 \lambda \alpha^{-1} & - \left(\frac12 \gamma \Lambda + \tau\right) \alpha^{-1} & \sigma \gamma^{-1} & \alpha^{-1} \tau \\ \kappa^{-1} \tau & 0 & 0 & \tilde{\theta} \end{pmatrix} \,.
\end{align}

\subsection{Diagonalization for 3rd-TMG}

Let us now focus specifically on the linearization around AdS$_3$, i.e., let us assume that the cosmological constant $\Lambda$ of the maximally symmetric background is negative, so that we can write it in terms of the AdS length $\ell$ as
\begin{align}
  \Lambda = - \frac{1}{\ell^2} \,.
\end{align}
We take $\ell$ to be positive ($\ell>0$) without loss of generality. To determine whether the spectrum of linearized modes of 3rd-TMG and 3rd-GMG around AdS$_3$ is ghost- and tachyon-free, we need to diagonalize their linearized Lagrangians, i.e., put them in a form in which all fluctuation fields are decoupled. This is done by switching to a basis for the fluctuations in which their mass matrices $\tilde{\mathcal{M}}$ and $\mathcal{M}$ are diagonal. Before addressing this for the full linearized 3rd-GMG Lagrangian \eqref{eq:L3rdGMGlin}, let us first do this diagonalization for the special case of 3rd-TMG. Using \eqref{eq:Lambda2}, one can see that the characteristic polynomial of the matrix $\tilde{\mathcal{M}}$ factorizes as the following product of two quadratic polynomials:
\begin{align}
  \label{eq:charpoly3rdTMG}
  \left(x^2 + \Lambda \right) \left(x^2 - \left(\tilde{\theta} + \frac{\sigma}{\gamma}\right) x + \frac{\sigma}{\gamma}\tilde{\theta} + \frac{\tau}{\gamma}\right) \,.
\end{align}
The 4 eigenvalues of the mass-matrix $\tilde{\mathcal{M}}$ are then found to be given by:
\begin{align}
  \label{eq:eigvalsbeta0}
  \Big\{\frac{1}{\ell}\,, -\frac{1}{\ell} \,, m_+ \,, m_-\Big\}
\end{align}
where
\begin{align}
  \label{eq:eigvalsbeta02}
   m_\pm = \frac12 \left(\tilde{\theta} + \sigma \gamma^{-1}\right) \pm \frac12 \sqrt{\left(\tilde{\theta} - \sigma\gamma^{-1}\right)^2 - 4 \tau\gamma^{-1}} \,.
\end{align}
In what follows, we will assume that these eigenvalues are all different. We will comment on some of the properties of 3rd-TMG, at points in its parameter space where some of these eigenvalues are degenerate, in Appendix \ref{app:crpt3rdtmg}. 

We collect the eigenvectors belonging to the eigenvalues \eqref{eq:eigvalsbeta0} (in that order) in the columns of the following matrix $\tilde{V}$:
\begin{align}
  \label{eq:tildeV}
  \tilde{V} = \begin{pmatrix} 1 & 1 & \tilde{\theta} - m_+ & \tilde{\theta} - m_- \\ \frac{1}{\ell} & - \frac{1}{\ell} & m_+ \left(\tilde{\theta} - m_+\right) & m_- \left(\tilde{\theta} - m_-\right) \\ - \gamma \alpha^{-1} \frac{\Lambda}{2} & -\gamma \alpha^{-1} \frac{\Lambda}{2} & \gamma \alpha^{-1} \left(m_+^2 + \frac{\Lambda}{2} \right) \left(\tilde{\theta} - m_+\right) & \gamma \alpha^{-1} \left(m_-^2 + \frac{\Lambda}{2}\right) \left(\tilde{\theta} - m_-\right) \\ \tilde{\theta} + \frac{1}{\ell} & \tilde{\theta} - \frac{1}{\ell} & - \kappa^{-1} \tau & -\kappa^{-1}\tau \end{pmatrix} \,.
\end{align}

Performing the linear field redefinition
\begin{align}
  \label{eq:redeftildeV}
  \begin{pmatrix} \tte_{\mu}{}^{a} \\ \ttw_{\mu}{}^{a} \\ \tth_{\mu}{}^{a} \\ \ttv_{\mu}{}^{a} \end{pmatrix} = \tilde{V} \begin{pmatrix} \ttq^{(+)}_{\mu}{}^{a} \\ \ttq^{(-)}_{\mu}{}^{a} \\ \ttp^{(+)}_{\mu}{}^{a} \\ \ttp^{(-)}_{\mu}{}^{a} \end{pmatrix} \,,
\end{align}
in \eqref{eq:LEMGMGlin}, one finds that the linearized Lagrangian of 3rd-TMG assumes the diagonalized form:

\begin{align}
  \label{eq:LEMTMGlindiag}
  \mathcal{L}^{\mathrm{lin}}_{\mathrm{3rd-TMG}} &= \tilde{a}_+\, \varepsilon^{\mu\nu\rho} \ttq^{(+)}_{\mu}{}^{a} \left( D[\mathring{\omega}]_{\nu} \ttq^{(+)}_{\rho a} + \frac{1}{\ell} \varepsilon_{abc} \ttq^{(+)}_{\nu}{}^{b} \mathring{e}_{\rho}{}^{c} \right) \nonumber \\ & \qquad + \tilde{a}_-\, \varepsilon^{\mu\nu\rho} \ttq^{(-)}_{\mu}{}^{a} \left( D[\mathring{\omega}]_{\nu} \ttq^{(-)}_{\rho a} - \frac{1}{\ell} \varepsilon_{abc} \ttq^{(-)}_{\nu}{}^{b} \mathring{e}_{\rho}{}^{c} \right) \nonumber \\ & \qquad + \tilde{b}_+\, \varepsilon^{\mu\nu\rho} \ttp^{(+)}_{\mu}{}^{a} \left( D[\mathring{\omega}]_{\nu} \ttp^{(+)}_{\rho a} + m_+ \varepsilon_{abc} \ttp^{(+)}_{\nu}{}^{b} \mathring{e}_{\rho}{}^{c} \right) \nonumber \\ & \qquad + \tilde{b}_-\, \varepsilon^{\mu\nu\rho} \ttp^{(-)}_{\mu}{}^{a} \left( D[\mathring{\omega}]_{\nu} \ttp^{(-)}_{\rho a} + m_- \varepsilon_{abc} \ttp^{(-)}_{\nu}{}^{b} \mathring{e}_{\rho}{}^{c} \right) \,.
\end{align}
Here, the coefficients $\tilde{a}_\pm$ and $\tilde{b}_\pm$ are given by:
\begin{subequations}
  \label{eq:abpmTMG}
\begin{align}
  \tilde{a}_\pm &= \tau \mp \frac{2\sigma}{\ell} - 2 \gamma \Lambda + \kappa \left(\tilde{\theta} \pm \frac{1}{\ell}\right)^2 \,, \label{eq:apmTMG} \\
  \tilde{b}_\pm &= \left(\tilde{\theta} - m_\pm\right)^2 \left(\tau - 2 \sigma m_\pm + 3 \gamma m_\pm^2 + \gamma \Lambda\right) + \kappa^{-1} \tau^2 \,. \label{eq:bpmTMG}
\end{align}
\end{subequations}
For the unitarity analysis, it will prove useful to rewrite these coefficients in a way that no longer contains the parameters $\sigma$, $\tau$ and $\kappa$. This can be done by making use of the Vieta relations for the sum and product of $m_\pm$:
\begin{align}
  \label{eq:Vieta3rdTMG}
  m_+ + m_- = \tilde{\theta} + \frac{\sigma}{\gamma} \,, \qquad \qquad \qquad m_+ m_- = \frac{\sigma}{\gamma} \tilde{\theta} + \frac{\tau}{\gamma} \,.
\end{align}
Using these to eliminate $\sigma$ and $\tau$, one finds
\begin{align}
  \label{eq:tildeabms}
  \tilde{a}_\pm = \mp \frac{2 \gamma}{\ell^2} \frac{\left(\ell m_+ \mp 1 \right) \left(\ell m_- \mp 1\right)}{\ell \tilde\theta \mp 1} \,, \qquad \quad \tilde{b}_\pm = - \gamma \left(m_\pm - m_\mp\right) \left(\tilde{\theta} - m_\pm\right) \left(m_\pm^2 + \Lambda\right) \,.
\end{align}
Note that the denominator of $\tilde{a}_\pm$ is always non-zero, since if it were zero, equation~\eqref{eq:Lambda2} would reduce to $\tau/\kappa = 0$, and we assume that $\tau$ and $\kappa$ are both non-zero (and finite). Likewise, the factors $\tilde{\theta} - m_\pm$ that appear in $\tilde{b}_\pm$ are also non-zero. This can be seen from the Vieta relations \eqref{eq:Vieta3rdTMG}. If $\tilde{\theta} - m_\pm = 0$, one would have that $m_\mp = \sigma/\gamma$, as a consequence of the first of the relations \eqref{eq:Vieta3rdTMG}. The second Vieta relation \eqref{eq:Vieta3rdTMG} and finiteness of $\gamma$ would then imply that $\tau$ vanishes, in contradiction to our assumptions.

Let us stress that, in diagonalizing the linearized 3rd-TMG Lagrangian \eqref{eq:L3rdGMGlin} (with $\beta=0$), we have assumed that the roots of the characteristic polynomial \eqref{eq:charpoly3rdTMG} are non-degenerate. When this is not the case the above diagonalization procedure breaks down. Indeed, when $m_\pm$ and $\pm 1/\ell$ are not all distinct, some of the eigenvectors collected in the matrix $\tilde{V}$, given in \eqref{eq:tildeV}, are proportional to each other, and the field redefinition \eqref{eq:redeftildeV} is no longer invertible. Moreover, as can be seen from \eqref{eq:tildeabms}, at least two of the coefficients $\tilde{a}_{\pm}$ and $\tilde{b}_{\pm}$ then vanish, so that the diagonal Lagrangian \eqref{eq:LEMTMGlindiag} contains fewer than the four fields that are needed to describe linearized 3rd-TMG. Although---when degeneracies occur among the roots of \eqref{eq:charpoly3rdTMG}, the linearized 3rd-TMG Lagrangian cannot be brought into diagonal form---it is possible to rewrite it in Jordan normal form. We will not do this here and instead refer to Appendix~\ref{app:crpt3rdtmg} for a discussion of some properties of 3rd-TMG at points in its parameter space, where $m_\pm$ and $\pm 1/\ell$ are not all different.

\subsection{Diagonalization for 3rd-GMG}

Let us now turn to the diagonalization of the full 3rd-GMG linearized Lagrangian \eqref{eq:L3rdGMGlin}. In this case, the characteristic polynomial of the mass matrix $\mathcal{M}$ is given by:
\begin{align}
  \label{eq:charpoly3rdGMG}
          & (x^2 + \Lambda) \left[x^3 - x^2 \left( \frac{\gamma}{\beta} + \theta \right) + x \left(\frac{\Lambda}{2} + \frac{\sigma+\gamma  \theta}{\beta } \right) - \left( \frac{\Lambda\theta}{2}+\frac{\sigma  \theta + \tau}{\beta } \right) \right] \,, 
	\end{align}
        so that the five eigenvalues of $\mathcal{M}$ are given by
        \begin{align}
          \Big\{\frac{1}{\ell} \,, -\frac{1}{\ell} \,, m_1 \,, m_2 \,, m_3 \Big\}\,,
        \end{align}
        where $m_{1,2,3}$ are the 3 roots of the cubic polynomial in square parentheses in \eqref{eq:charpoly3rdGMG}, which we require to be real. In what follows, we will assume that these five eigenvalues are all different. We will defer a discussion of properties of 3rd-GMG, at points in its parameter space where some degeneracies among these eigenvalues occur, to Section \ref{ssec:critpoints}.

        We denote the eigenvectors belonging to the eigenvalues $\pm 1/\ell$ by $V_{\pm}$ and choose them to be normalized as follows:
        \begin{align}
          V_\pm = \begin{pmatrix} 1 \\ \pm \frac{1}{\ell} \\ - \alpha^{-1} \gamma \frac{\Lambda}{2} \\ \theta \pm \frac{1}{\ell} \\ - \frac{\Lambda}{2}  \end{pmatrix} \,.
        \end{align}
        Likewise, we denote the eigenvectors belonging to $m_i$ ($i=1,2,3$) by $V_i$. We choose them as
        \begin{align}
          V_i &= \begin{pmatrix} m_i - \theta \\ m_i(m_i - \theta) \\ - \alpha^{-1} \beta \left[m_i^3 - \gamma \beta^{-1} m_i^2 + \Lambda m_i - \gamma \beta^{-1} \frac{\Lambda}{2} \right] (m_i - \theta) \\ \kappa^{-1} \tau \\ \left(m_i^2 + \frac{\Lambda}{2}\right) \left(m_i - \theta\right) \end{pmatrix} \,.
        \end{align}
Collecting all eigenvectors in the matrix $V$
\begin{align}
  \label{eq:defVmat}
   V = \begin{pmatrix} V_+ & V_- & V_1 & V_2 & V_3 \end{pmatrix} \,,  
\end{align}
and performing the field redefinition
\begin{align}
  \label{eq:Vredef}
  \begin{pmatrix} \tte_{\mu}{}^{a} \\ \ttw_{\mu}{}^{a} \\ \tth_{\mu}{}^{a} \\ \ttv_{\mu}{}^{a} \\ \ttf_{\mu}{}^{a} \ \end{pmatrix} = V \begin{pmatrix} \ttq^{(+)}_{\mu}{}^{a} \\ \ttq^{(-)}_{\mu}{}^{a} \\ \ttp^{(1)}_{\mu}{}^{a} \\ \ttp^{(2)}_{\mu}{}^{a} \\ \ttp^{(3)}_{\mu}{}^{a} \end{pmatrix} \,,
\end{align}
in \eqref{eq:L3rdGMGlin}, one finds the following diagonalized Lagrangian:
\begin{align}
  \label{eq:LEMGMGlindiag}
  \mathcal{L}^{\mathrm{lin}}_{\mathrm{3rd-GMG}} &= a_+\, \varepsilon^{\mu\nu\rho} \ttq^{(+)}_{\mu}{}^{a} \left( D[\mathring{\omega}]_{\nu} \ttq^{(+)}_{\rho a} + \frac{1}{\ell} \varepsilon_{abc} \ttq^{(+)}_{\nu}{}^{b} \mathring{e}_{\rho}{}^{c} \right) \nonumber \\ & \qquad + a_-\, \varepsilon^{\mu\nu\rho} \ttq^{(-)}_{\mu}{}^{a} \left( D[\mathring{\omega}]_{\nu} \ttq^{(-)}_{\rho a} - \frac{1}{\ell} \varepsilon_{abc} \ttq^{(-)}_{\nu}{}^{b} \mathring{e}_{\rho}{}^{c} \right) \nonumber \\ & \qquad + b_1\, \varepsilon^{\mu\nu\rho} \ttp^{(1)}_{\mu}{}^{a} \left( D[\mathring{\omega}]_{\nu} \ttp^{(1)}_{\rho a} + m_1 \varepsilon_{abc} \ttp^{(1)}_{\nu}{}^{b} \mathring{e}_{\rho}{}^{c} \right) \nonumber \\ & \qquad + b_2\, \varepsilon^{\mu\nu\rho} \ttp^{(2)}_{\mu}{}^{a} \left( D[\mathring{\omega}]_{\nu} \ttp^{(2)}_{\rho a} + m_2 \varepsilon_{abc} \ttp^{(2)}_{\nu}{}^{b} \mathring{e}_{\rho}{}^{c} \right) \nonumber \\ & \qquad + b_3\, \varepsilon^{\mu\nu\rho} \ttp^{(3)}_{\mu}{}^{a} \left( D[\mathring{\omega}]_{\nu} \ttp^{(3)}_{\rho a} + m_3 \varepsilon_{abc} \ttp^{(3)}_{\nu}{}^{b} \mathring{e}_{\rho}{}^{c} \right) \,,
\end{align}
where the coefficients $a_\pm$, $b_{1,2,3}$ are given by:
\begin{subequations}
  \label{eq:abpmGMG}
\begin{align}
  a_\pm &= \mp \frac{2 \beta \left(\ell m_1 \mp 1 \right) \left(\ell m_2 \mp 1 \right) \left(\ell m_3 \mp 1 \right)}{\ell^3 \left(\theta \ell \mp 1 \right)} \,, \label{eq:apmGMG} \\
  b_1 &= -\ell^{-2} \left(m_1-m_2\right) \left(m_3-m_1\right)\left(\ell^2 m_1^2-1\right) \left(\beta  \left(m_2+m_3\right)-\gamma \right)\,, \label{eq:b1GMG} \\
  b_2 &= -\ell^{-2} \left(m_1-m_2\right) \left(m_2-m_3\right) \left(\ell^2 m_2^2-1\right) \left(\beta  \left(m_1+m_3\right) -\gamma \right) \,, \label{eq:b2GMG} \\
  b_3 &= -\ell^{-2} \left(m_3-m_1\right) \left(m_2-m_3\right) \left(\ell^2 m_3^2-1\right) \left(\beta  \left(m_1+m_2\right) - \gamma \right) \,. \label{eq:b3GMG}
\end{align}
\end{subequations}
Here, we used the Vieta formulas
\begin{align}
  \label{eq:Vieta3rdGMG}
  m_1 + m_2 + m_3 &= \frac{\gamma}{\beta} + \theta \,, \qquad \qquad
  m_1 m_2 + m_1 m_3 + m_2 m_3 = \frac{\Lambda}{2} + \frac{\sigma + \gamma \theta}{\beta} \,, \nonumber \\
  m_1 m_2 m_3 &= \frac{\Lambda \theta}{2} + \frac{\sigma \theta + \tau}{\beta} \,.
\end{align}
We note again that the denominator of $a_\pm$ is always non-zero, since if it were zero, eq.~\eqref{eq:Lambda} would reduce to $\tau/\kappa = 0$, and we assume that $\tau$ and $\kappa$ are both non-zero (and finite). Moreover, the factors $\beta (m_2 + m_3) - \gamma$, $\beta (m_1 + m_3) - \gamma$ and $\beta (m_1 + m_2) - \gamma$ that appear in $b_1$, $b_2$ and $b_3$ can also not be zero. Indeed, suppose that, e.g., $m_2 + m_3 = \gamma/\beta$. The first Vieta relation \eqref{eq:Vieta3rdGMG} then implies that $m_1 = \theta$. Using this in the second relation of \eqref{eq:Vieta3rdGMG}, one finds that $m_2 m_3 = \tfrac{\Lambda}{2} + \tfrac{\sigma}{\beta}$ and thus that $m_1 m_2 m_3 = \tfrac{\Lambda \theta}{2} + \tfrac{\sigma\theta}{\beta}$. From the last Vieta relation \eqref{eq:Vieta3rdGMG}, one then gets that $\tau/\beta = 0$, which contradicts our assumptions that $\tau$ is non-zero and $\beta$ is finite. We thus conclude that $\beta (m_2 + m_3) - \gamma$ is non-zero, and the non-vanishing of $\beta (m_1 + m_3) - \gamma$ and $\beta (m_1 + m_2) - \gamma$ can be obtained similarly. 

As in the case of 3rd-TMG, we have, for this diagonalization of the 3rd-GMG Lagrangian \eqref{eq:L3rdGMGlin}, assumed that the roots of the characteristic polynomial \eqref{eq:charpoly3rdGMG} are non-degenerate. The diagonalization procedure breaks down when $m_1$, $m_2$, $m_3$ and $\pm 1/\ell$ are not all distinct, since some of the eigenvectors, collected in the matrix $V$ of \eqref{eq:defVmat}, become linearly dependent and the field redefinition \eqref{eq:Vredef} is not invertible. As in 3rd-TMG, at least two of the coefficients $a_{\pm}$, $b_1$, $b_2$ and $b_3$ vanish, so the diagonal Lagrangian \eqref{eq:LEMGMGlindiag} contains fewer than the five fields of linearized 3rd-GMG. When degeneracies among the roots of \eqref{eq:charpoly3rdGMG} occur, the linearized 3rd-GMG Lagrangian can at best be brought in Jordan normal form. We will postpone a discussion of properties of 3rd-GMG, when $m_1$, $m_2$, $m_3$ and $\pm 1/\ell$ are not all different, to Section \ref{sec:specpoints}. 

The linearized Lagrangians \eqref{eq:LEMTMGlindiag} and \eqref{eq:LEMGMGlindiag} each contain two types of terms. They both have two terms of the form:
\begin{align}
  \label{eq:termlinLmassless}
  a \varepsilon^{\mu\nu\rho} q_{\mu}{}^{a} \left( D[\mathring{\omega}]_{\nu} q_{\rho a} \pm \frac{1}{\ell} \varepsilon_{abc} q_{\nu}{}^{b} \mathring{e}_{\rho}{}^{c} \right) \,,
\end{align}
as well as two or three terms of the form
\begin{align}
  \label{eq:termlinL}
  b\, \varepsilon^{\mu\nu\rho} p_{\mu}{}^{a} \left( D[\mathring{\omega}]_{\nu} p_{\rho a} + m \varepsilon_{abc} p_{\nu}{}^{b} \mathring{e}_{\rho}{}^{c} \right) \,, \qquad \quad \text{with } m \neq \pm \frac{1}{\ell} \,.
\end{align}
A fluctuation $q_{\mu}{}^{a}$ that is described by the linearized Lagrangian \eqref{eq:termlinLmassless} corresponds to a massless mode. The reason for this is that \eqref{eq:termlinLmassless} is invariant under the following gauge symmetry with parameters $\zeta^{a}$:
\begin{align}
  \delta q_{\mu}{}^{a} &= D[\mathring{\omega}]_{\mu} \zeta^{a} \mp \frac{1}{\ell} \varepsilon^{a}{}_{bc} \zeta^{b} \mathring{e}_{\mu}{}^{c} \,.
\end{align}
Terms of the form \eqref{eq:termlinL} are not invariant under a gauge symmetry and should thus be interpreted as massive modes of helicity $\pm 2$. In the next section, we will see explicitly how the mass parameter $m$ in \eqref{eq:termlinL} is related to the physical mass of a massive graviton mode. 

\section{Unitarity analysis} \label{sec:unitarity}

In this section, we will discuss under which conditions 3rd-TMG and 3rd-GMG in AdS$_3$ can correspond to unitary models of three-dimensional gravity. We distinguish between perturbative and non-perturbative unitarity. By perturbative unitarity of a 3-dimensional gravity theory, we mean that the physical modes that are propagated by its Lagrangian are neither tachyonic nor ghostlike. Around an AdS$_3$ vacuum, the theory's asymptotic symmetry algebra consists of two copies of the Virasoro algebra and is thus characterized by two central charges. The 3-dimensional gravity model is said to be non-perturbatively unitary if, in addition to the absence of tachyons and ghosts, these two central charges are both positive. According to holographic logic, the model's asymptotic symmetry algebra coincides with the symmetry algebra of a dual 2-dimensional CFT. The positivity of both central charges is then a necessary condition for unitarity of the conjectured dual CFT.

\subsection{Perturbative and non-perturbative unitarity requirements} \label{ssec:conditions}

Whether a 3-dimensional gravity theory is perturbatively unitary, i.e., tachyon- and ghost-free, can be determined from its linearized Lagrangian. As seen from \eqref{eq:LEMTMGlindiag} and \eqref{eq:LEMGMGlindiag}, the linearized Lagrangian contains terms of the form \eqref{eq:termlinL}. 
For $m \neq \pm 1/\ell$, a single such term describes the linearized dynamics of a massive spin-2 mode. As discussed in \cite{Bergshoeff:2014pca,Bergshoeff:2010iy}, the condition that this mode is not tachyonic is:
\begin{align} \label{eq:noTachyon}
    m^2 > \frac{1}{\ell^2}\ ( > 0) \,.
\end{align}

To find out when the mode that is propagated by the term \eqref{eq:termlinL} does not correspond to a ghost, we follow \cite{Bergshoeff:2014pca} and consider the following linear Lagrangian for fields $q_{\mu}{}^{a}$ and $s_{\mu}{}^{a}$:
\begin{align}
  \label{eq:LFPqs}
  \mathcal{L}_{\mathrm{FP}} = A \varepsilon^{\mu\nu\rho} \left( q_{\mu}{}^{a} D[\mathring{\omega}]_{\nu} s_{\rho a} + \frac12 \varepsilon_{abc} \mathring{e}_{\mu}{}^{a} s_{\nu}{}^{b} s_{\rho}{}^{c} + \frac12 m^2 \varepsilon_{abc} \mathring{e}_{\mu}{}^{a} q_{\nu}{}^{b} q_{\rho}{}^{c} \right) \,.
\end{align}
The field $s_{\mu}{}^{a}$ can be expressed in terms of $q_{\mu}{}^{a}$ by solving it from its own equation of motion:
\begin{align}
  \label{eq:sols}
  s_{\mu}{}^{a} &= -\epsilon^{\nu\rho\sigma} \mathring{e}_{\nu}{}^{a} \mathring{D}_{\rho} \left(q_{\sigma\mu} + b_{\sigma\mu}\right) + \frac12 \mathring{e}_{\mu}{}^{a} \epsilon^{\nu\rho\sigma} \mathring{D}_{\nu} b_{\rho\sigma} \,,
\end{align}
where
\begin{align}
  q_{\mu\nu} \equiv q_{(\mu}{}^{a} \mathring{e}_{\nu)a} \,, \qquad \qquad \qquad b_{\mu\nu} \equiv q_{[\mu}{}^{a} \mathring{e}_{\nu]a} \,,
\end{align}
and where $\mathring{D}_{\mu}$ denotes the covariant derivative with respect to the Levi-Civita connection $\mathring{\Gamma}^{\mu}_{\nu\rho}$ of the background metric $\mathring{g}_{\mu\nu}$.
After substituting the solution \eqref{eq:sols} for $s_{\mu}{}^{a}$ in the Lagrangian \eqref{eq:LFPqs}, one finds 
\begin{align}
  \label{eq:LFPqb}
  \mathcal{L}_{\mathrm{FP}} &= A \mathring{e} \left[q^{\mu\nu} \mathcal{G}_{\mu\nu}(q) + \frac12 \mathcal{M}^2 \left(q^{\mu\nu} q_{\mu\nu} - q^2 \right) \right] - \frac{A}{2} \mathring{e} \mathcal{M}^2 b^{\mu\nu} b_{\mu\nu} \,, \qquad \text{with }\ \mathcal{M}^2 \equiv m^2 + \Lambda \,,
\end{align}
where the shift with $\Lambda$ in $\mathcal{M}^2$ arises from commutators of background covariant derivatives. Here, $\mathring{e} = \det(\mathring{e}_{\mu}{}^{a})$, the indices $\mu$, $\nu$ on $q_{\mu\nu}$ and $b_{\mu\nu}$ are raised with the background (inverse) metric $\mathring{g}^{\mu\nu}$ and $q = \mathring{g}^{\mu\nu} q_{\mu\nu}$. The linearized Einstein tensor $\mathcal{G}_{\mu\nu}(q)$ that appears in \eqref{eq:LFPqb} is defined by:
\begin{align}
  \mathcal{G}_{\mu\nu}(q) \equiv& -\frac12 \mathring{D}^{\rho} \mathring{D}_{\rho} q_{\mu\nu} + \frac12 \mathring{g}_{\mu\nu} \mathring{D}^{\rho} \mathring{D}_{\rho} q + \mathring{D}_{(\mu} \mathring{D}^{\rho} q_{\nu)\rho} - \frac12 \mathring{D}_{\mu} \mathring{D}_{\nu} q - \frac12 \mathring{g}_{\mu\nu} \mathring{D}^\rho \mathring{D}^{\sigma} q_{\rho\sigma} + \Lambda q_{\mu\nu} \,.
\end{align}
The field $b_{\mu\nu}$ appears as a non-propagating auxiliary field in \eqref{eq:LFPqb}; integrating it out shows that the Lagrangian \eqref{eq:LFPqs} is classically equivalent to the Fierz-Pauli Lagrangian for the spin-2 field $q_{\mu\nu}$ of mass $\mathcal{M}$ in an AdS$_3$ background:
\begin{align}
  \label{eq:LFPq}
  \mathcal{L}_{\mathrm{FP}} &= A \mathring{e} \left[q^{\mu\nu} \mathcal{G}_{\mu\nu}(q) + \frac12 \mathcal{M}^2 \left(q^{\mu\nu} q_{\mu\nu} - q^2 \right) \right] \,.
\end{align}
Note that the no-tachyon condition \eqref{eq:noTachyon} is equivalent to $\mathcal{M}^2 > 0$, i.e., the positivity of the graviton mass-squared. The degrees of freedom, whose dynamics is described by \eqref{eq:LFPq}, are not ghostlike, provided the parameter $A$ is negative:
\begin{align}
  \label{eq:LFPghostfree}
  A < 0 \,.
\end{align}

The Fierz-Pauli Lagrangian \eqref{eq:LFPq} describes the propagation of 2 massive spin-2 modes that are exchanged by parity. This can be made clear by performing the following field redefinition in the classically equivalent Lagrangian \eqref{eq:LFPqs}:
\begin{align}
  q_{\mu}{}^{a} = q_{+ \mu}{}^{a} + q_{- \mu}{}^{a} \,, \qquad \qquad \qquad s_{\mu}{}^{a} = m \left(q_{+ \mu}{}^{a} - q_{- \mu}{}^{a} \right) \,.
\end{align}
This field redefinition brings \eqref{eq:LFPqs} in diagonalized form:
\begin{align}
  \label{eq:LFPdiag}
  \mathcal{L}_{\mathrm{FP}} =& A m \varepsilon^{\mu\nu\rho} \left[q_{+\mu}{}^{a} D[\mathring{\omega}]_{\nu} q_{+\rho a} + m \varepsilon_{abc} \mathring{e}_{\mu}{}^{a} q_{+\nu}{}^{b} q_{+\rho}{}^{c} \right] \nonumber \\ & - A m \varepsilon^{\mu\nu\rho} \left[q_{-\mu}{}^{a} D[\mathring{\omega}]_{\nu} q_{-\rho a} - m \varepsilon_{abc} \mathring{e}_{\mu}{}^{a} q_{-\nu}{}^{b} q_{-\rho}{}^{c} \right] \,,
\end{align}
showing explicitly that the Fierz-Pauli Lagrangian propagates two massive modes $q_{\pm \mu}{}^{a}$ of helicity $\pm 2$. As the equivalence of \eqref{eq:LFPdiag} with the Fierz-Pauli Lagrangian \eqref{eq:LFPq} shows, the requirement that both modes $q_{\pm \mu}{}^{a}$ do not correspond to ghost degrees of freedom is given by \eqref{eq:LFPghostfree}. The Lagrangian \eqref{eq:termlinL} takes on the form of only one of the terms of \eqref{eq:LFPdiag}. We thus see that we need to  have
\begin{align}
  \frac{b}{m} < 0 \,,
\end{align}
in order to ensure that \eqref{eq:termlinL} does not describe a ghost. The conditions that \eqref{eq:termlinL} is perturbatively unitary are then given by
\begin{align}
  \label{eq:pertunit}
  m^2 > \frac{1}{\ell^2} \ \ \ \text{and} \ \ \ \frac{b}{m} < 0 \qquad \Leftrightarrow \qquad m^2 > \frac{1}{\ell^2} \ \ \ \text{and} \ \ \ b\, m < 0 \,,
\end{align}
where on the right-hand side we used the no-tachyon condition \eqref{eq:noTachyon}, which implies that $m^2 > 0$. 

Let us turn next to the central charges of the 2 copies of the Virasoro algebra that constitute the asymptotic symmetry algebra of 3rd-GMG around an (asymptotically) AdS$_3$ vacuum. Following the prescription of \cite{Bergshoeff:2019rdb}, these central charges $c^\pm$ are given by
\begin{align}
  \label{eq:cpmgen}
  c^\pm = \frac{3 \ell}{2 G_{\mathrm{N}}} \left(- g_{e\omega} - c_h g_{h\omega} - c_k g_{k\omega} - c_f g_{f\omega} \pm \frac{1}{\ell} g_{\omega\omega}\right)  \,.
\end{align}
Here, $G_{\mathrm{N}}$ is the three-dimensional Newton constant. The constants $g_{e\omega}$, $g_{h\omega}$, $g_{k\omega}$, $g_{f\omega}$ and $g_{\omega\omega}$ can be read off as prefactors of the $e_{\mu}{}^{a} \partial_{\nu} \omega_{\rho a}$, $h_{\mu}{}^{a} \partial_{\nu} \omega_{\rho a}$, $k_{\mu}{}^{a} \partial_{\nu} \omega_{\rho a}$, $f_{\mu}{}^{a} \partial_{\nu} \omega_{\rho a}$ and $\omega_{\mu}{}^{a} \partial_{\nu} \omega_{\rho a}$ terms of the 3rd-GMG Lagrangian in the form \eqref{eq:L3rdGMGalt}, according to the following normalization
\begin{align}
  \tilde{\mathcal{L}}_{\mathrm{3rd-GMG}} &= \varepsilon^{\mu\nu\rho} \big[ 
  g_{e\omega} e_{\mu}{}^{a} \partial_{\nu} \omega_{\rho a} + 
   g_{h\omega} h_{\mu}{}^{a} \partial_{\nu} \omega_{\rho a} + 
   g_{k\omega} k_{\mu}{}^{a} \partial_{\nu} \omega_{\rho a} + 
   g_{f\omega} f_{\mu}{}^{a} \partial_{\nu} \omega_{\rho a} \nonumber \\ & \qquad + \frac{1}{2}g_{\omega\omega} \omega_{\mu}{}^{a} \partial_{\nu} \omega_{\rho a} + \cdots \big] \,.
\end{align}
By comparing this with \eqref{eq:L3rdGMGalt}, one sees that
\begin{align}
  \label{eq:gconsts}
  g_{e\omega} = -2\sigma \,, \qquad g_{h\omega} = 0 \,, \qquad g_{k\omega} = 2\kappa, \qquad g_{f\omega} = -2\beta \,, \qquad g_{\omega\omega} = 2(\gamma + \kappa) \,.
\end{align}
The constants $c_h$, $c_k$ and $c_f$ that appear in \eqref{eq:cpmgen}  are the proportionality factors between the background values $\mathring{h}_{\mu}{}^{a}$, $\mathring{k}_{\mu}{}^{a}$, $\mathring{f}_{\mu}{}^{a}$ and $\mathring{e}_{\mu}{}^{a}$:
\begin{align}
  \mathring{h}_{\mu}{}^{a} = c_h \, \mathring{e}_{\mu}{}^{a} \,, \qquad \qquad \quad \mathring{k}_{\mu}{}^{a} = c_k \, \mathring{e}_{\mu}{}^{a} \,, \qquad \qquad \quad \mathring{f}_{\mu}{}^{a} = c_f \, \mathring{e}_{\mu}{}^{a} \,. 
\end{align}
They can be read off from \eqref{eq:backgroundfhk}: 
\begin{align}
  \label{eq:cconsts}
  c_h = - \frac{\gamma}{2\alpha} \Lambda \,, \qquad \qquad \quad c_k = \theta \,, \qquad \qquad \quad c_f = - \frac{\Lambda}{2} \,.
\end{align}
Using \eqref{eq:gconsts} and \eqref{eq:cconsts} in \eqref{eq:cpmgen}, one sees that the central charges of the asymptotic symmetry algebra of 3rd-GMG around AdS$_3$ are given by:
\begin{align}
  \label{eq:ccpmGMG}
  c^\pm_{\mathrm{3rd-GMG}} &= \frac{3\ell}{G_{\mathrm{N}}} \Big(\sigma - \theta \kappa - \frac{\Lambda}{2} \beta \pm \frac{1}{\ell} \left(\gamma + \kappa\right) \Big) \,.
\end{align}
For the 3rd-TMG case ($\beta = 0$), this reduces to
\begin{align}
  \label{eq:ccpmTMG}
  c^\pm_{\mathrm{3rd-TMG}} &= \frac{3\ell}{G_{\mathrm{N}}} \Big(\sigma - \tilde\theta \kappa  \pm \frac{1}{\ell} \left(\gamma + \kappa\right) \Big) \,.
\end{align}
Here, we recall that $\theta$ and $\tilde{\theta}$ are defined in equations~\eqref{eq:theta} and \eqref{eq:tildetheta}. Note that for $\beta=0=\gamma$, the central charge formulas \eqref{eq:ccpmGMG} and \eqref{eq:ccpmTMG} match with the one of MMG given in \cite{Deger:2023eah}. Likewise, for $\kappa = 0 = \tau$, the central charges \eqref{eq:ccpmGMG} reproduce those of GMG, that were found in \cite{Bergshoeff:2019rdb}.\,\footnote{To do this, one needs to translate our parameters to those of \cite{Bergshoeff:2019rdb}, by comparing the action \eqref{eq:L3rdGMGalt} with eq. (4.8) in \cite{Bergshoeff:2019rdb}.}

In the next two subsections, we will use the conditions \eqref{eq:pertunit} and the expressions \eqref{eq:ccpmTMG} and \eqref{eq:ccpmGMG} to discuss perturbative and non-perturbative unitarity of 3rd-TMG and 3rd-GMG.

\subsection{Third-Way Extended Topologically Massive Gravity} \label{ssec:3rdTMGunit}

Let us first show that there is no region in the parameter space of 3rd-TMG in which the theory exhibits non-perturbative unitarity.\,\footnote{Note that the limit to MMG, in which $\gamma = 0$, is singular, and leads to one propagating degree of freedom less than 3rd-TMG. Therefore the unitarity analysis presented here can not be applied to MMG, which indeed has a region, in which the clash between perturbative and non-perturbative unitarity is avoided.} Using \eqref{eq:tildeabms}, the conditions of perturbative unitarity \eqref{eq:pertunit}, applied to each of the two modes, become the two no-tachyon conditions and the two no-ghost conditions:
\begin{align}
  \label{eq:cond12}
m_{\pm}^2 > \frac{1}{\ell^2} \quad \text{and} \quad
\gamma \, (\tilde \theta-m_-)\, m_- < 0 \quad \text{and} \quad
\gamma \, (\tilde \theta-m_+)\, m_+ > 0\,,
\end{align}
where we assumed the masses are ordered as $m_- < m_+$. Now we check, for a given ordering of quantities $(0, m_-, m_+)$ as well as for a given ordering of 
$(\tilde\theta, m_-, m_+)$, if we can satisfy the inequalities \eqref{eq:cond12} by adjusting the sign of $\gamma$. The results are summarized in the following table:
\vspace{\abovedisplayskip}
\begin{center}
	\begin{tabular}{ccccc}
		\toprule
		& $\tilde\theta<m_-<m_+$ & $m_-<\tilde\theta<m_+$ & $m_-<m_+<\tilde\theta$ \\
		\midrule
		$m_- < m_+ <0$ & $\gamma: (-+) $ & $\gamma: (++) $ & $\gamma: (+-) $ \\
		$m_- < 0 < m_+$ & $\gamma: (--) $ & $\gamma: (+-)$ & $\gamma: (++)$  \\
		$0 < m_- < m_+$ & $\gamma: (+-) $ & $\gamma: (--) $ & $\gamma: (-+)$ \\
		\bottomrule
	\end{tabular}
      \end{center}
\vspace{\belowdisplayskip}
Here, the two $\pm$ signs in parentheses indicate the sign of $\gamma$ that is required by the no-ghost conditions of \eqref{eq:cond12} for $m_-$ and $m_+$, respectively. Perturbative unitarity is only possible in those regions where both signs for $\gamma$ are the same (and on top of that, the no-tachyon conditions are fulfilled). We are thus led to the following cases where 3rd-TMG can be perturbatively unitary:
      \begin{subequations}
        \label{eq:pertunit3rdTMGcases}
\begin{align}
&	\text{Case 1:} \qquad m_-<\tilde\theta<m_+<0 \quad \text{and} \quad \gamma > 0\\
&	\text{Case 2:} \qquad m_-<0<m_+<\tilde\theta \quad \text{and} \quad \gamma > 0\\
&	\text{Case 3:} \qquad \tilde\theta<m_-<0<m_+ \quad \text{and} \quad \gamma < 0\\
&	\text{Case 4:} \qquad 0<m_-<\tilde\theta<m_+ \quad \text{and} \quad \gamma < 0 \, .
\end{align}
\end{subequations}        
Using the first of the Vieta relations \eqref{eq:Vieta3rdTMG}, one concludes that in all of these four cases $\sigma < 0$. In particular, cases for which $\sigma=0$ are excluded, ruling out perturbative unitarity of EMG and EGMG. We furthermore note that in each of the 4 cases \eqref{eq:pertunit3rdTMGcases} it will be true that 
\begin{align}
\label{eq:pertunit3rdTMGcasesAlways1}
\gamma \, \tilde\theta  \, m_-  \, m_+ < 0\,,
\end{align}
and, due to the no-tachyon conditions of \eqref{eq:cond12}, in each of the 4 cases it will also be true that 
\begin{align}
\label{eq:pertunit3rdTMGcasesAlways2}
\tilde\theta^2 > \frac{1}{\ell^2}\,.
\end{align}

In addition to this, in order for the 3rd-TMG to be unitary at the non-perturbative level, both of its central charges \eqref{eq:ccpmTMG} need to be positive. We can use \eqref{eq:Lambda2} and \eqref{eq:ccpmTMG} to rewrite the expressions for $\tilde{a}_{\pm}$ given in \eqref{eq:apmTMG} as
\begin{align}
  \label{eq:apmcmp3rdtmg}
   \tilde{a}_{\pm} = \mp \frac{2 G_{\mathrm{N}}}{3 \ell^2} c_{\mathrm{3rd-TMG}}^{\mp} \,.
 \end{align}
Demanding that both $c^{+}_{\mathrm{3rd-TMG}}$ and $c^{-}_{\mathrm{3rd-TMG}}$ be positive leads to the following conditions on $\tilde{a}_{-}$ and $\tilde{a}_{+}$:
\begin{align}
  \label{eq:aminaplusposneg}
    \tilde{a}_{-} > 0 \quad \text{and} \quad  \tilde{a}_+ < 0 \,.
 \end{align}
Finally, using \eqref{eq:tildeabms}, we express the positivity of both central charges in terms of the masses $m_{\pm}$ and the parameters $\gamma$ and $\tilde{\theta}$:
\begin{align}
  &\gamma (\ell m_- +1)(\ell m_+ +1) (\ell\tilde\theta+1) > 0  \quad \text{and} \quad  \gamma (\ell m_- - 1)(\ell m_+ - 1) (\ell\tilde\theta - 1) > 0 \,.
\end{align}
On the other hand, due to \eqref{eq:pertunit3rdTMGcasesAlways1},
 \eqref{eq:pertunit3rdTMGcasesAlways2} and the no-ghost conditions of \eqref{eq:cond12}, perturbative unitarity implies that
\begin{align}
  &\gamma (\ell m_- +1)(\ell m_+ +1) (\ell\tilde\theta+1) < 0  \quad \text{and} \quad  \gamma (\ell m_- - 1)(\ell m_+ - 1) (\ell\tilde\theta - 1) < 0 \,.
\end{align}
Therefore, we cannot tune the parameters of 3rd-TMG to make it non-perturbatively unitary.

While it is not possible to simultaneously have perturbative and non-perturbative unitarity, it is still possible to have perturbative unitarity in each of the four cases given in \eqref{eq:pertunit3rdTMGcases}. In particular, it is possible to find values of the 3rd-TMG parameters, so that the corresponding values of $\tilde{\theta}$ and $m_\pm$ satisfy the inequalities given in \eqref{eq:pertunit3rdTMGcases}. Indeed, an example of numerical parameter values for each of these cases is given by:
\begin{subequations}
\begin{align}
    \text{Case 1:} &\qquad \lambda = -2\,,\quad \sigma = -2\,,\quad  \tau = -1\,,\quad  \gamma = 1 \,, \nonumber \\ & \qquad \Rightarrow \quad 
    m_- = -4.41 \,, \quad m_+ = -1.59 \,, \quad \tilde{\theta} = -4 \,, \\  
    \text{Case 2:} &\qquad \lambda = -2\,,\quad  \sigma = -2\,,\quad  \tau = 1\,,\quad  \gamma = 1 \,, \nonumber \\ & \qquad \Rightarrow \quad 
    m_- = -1.83 \,, \quad m_+ = 3.83 \,, \quad \tilde{\theta} = 4 \,, \\  
    \text{Case 3:} &\qquad \lambda = -2\,,\quad  \sigma  = -2\,,\quad  \tau = -1\,,\quad  \gamma = -1 \,, \nonumber \\ & \qquad \Rightarrow \quad 
    m_- = -3.83 \,, \quad m_+ = 1.83 \,, \quad \tilde{\theta} = -4 \,, \\  
    \text{Case 4:} &\qquad \lambda = -2\,,\quad  \sigma = -2\,,\quad  \tau = 1\,,\quad  \gamma = -1 \,, \nonumber \\ & \qquad \Rightarrow \quad 
    m_- = 1.59 \,, \quad m_+ = 4.41 \,, \quad \tilde{\theta} = 4 \,,
\end{align}
\end{subequations}
where we used $\ell=1$ in all cases.

\subsection{Third-Way Extended General Massive Gravity} \label{ssec:3rdGMGunit}

As in the case of 3rd-TMG, it is not possible for 3rd-GMG to be non-perturbatively unitary. To show this, we proceed as in Subsection~\ref{ssec:3rdTMGunit}: we adopt a particular ordering for the masses, $m_1 < m_2 < m_3$, and write down conditions for the perturbative unitarity of all modes.
The no-tachyon part of \eqref{eq:pertunit} becomes
\begin{align}
  \label{eq:pertunitGMGassum}
m_{1,2,3}^2 > \frac{1}{\ell^2} \,.
\end{align}
That, together with \eqref{eq:b1GMG}-\eqref{eq:b3GMG} and the first of the Vieta formulas \eqref{eq:Vieta3rdGMG}, enables us to write the no-ghost part of \eqref{eq:pertunit} as
\begin{align} 
  \label{eq:GMGconds}
 +\beta m_1 (\theta - m_1) < 0 
 \quad \text{and} \quad 
 -\beta m_2 (\theta - m_2) < 0 
 \quad \text{and} \quad
  +\beta m_3 (\theta - m_3) < 0 \,. 
\end{align}

Examining all orderings of $(0, m_1, m_2, m_3)$ and $(\theta, m_1, m_2, m_3)$ to find for which sign of $\beta$ the inequalities \eqref{eq:GMGconds} are satisfied, we are led to the following table:
\vspace{\abovedisplayskip}
\begin{center}
        \begin{tabular}{ccccc}
                \toprule
                 & $\theta<m_1$ & $m_1<\theta<m_2$ & $m_2<\theta<m_3$ & $m_3<\theta$ \\
                \midrule
                $m_1<m_2<m_3<0$ & $\beta: (-+-) $ & $\beta: (++-) $ & $\beta: (+--) $ & $\beta: (+-+) $ \\
                $m_1<m_2<0<m_3$ & $\beta: (-++) $ & $\beta: (+++)$ & $\beta: (+-+)$ & $\beta: (+--)$ \\
                $m_1<0<m_2<m_3$ & $\beta: (--+) $ & $\beta: (+-+)$ & $\beta: (+++)$ & $\beta: (++-)$ \\
                $0<m_1<m_2<m_3$ & $\beta: (+-+) $ & $\beta: (--+) $ & $\beta: (-++)$ & $\beta: (-+-) $\\
                \bottomrule
        \end{tabular}
\end{center}
\vspace{\belowdisplayskip}
Here, the three $\pm$ signs in parentheses indicate the sign of $\beta$ that is needed to satisfy the respective three conditions of \eqref{eq:GMGconds}. 
Since all equations in \eqref{eq:GMGconds} are satisfied only when the three signs for $\beta$ are the same, we find the following two cases where 3rd-GMG can be perturbatively unitary:
\begin{subequations}
  \label{eq:pertunit3rdGMGcases}
\begin{align}
\text{Case 1:}& \qquad m_1<\theta<m_2<0<m_3
            \quad  \text{and} \quad \beta > 0\\            \text{Case 2:}& \qquad m_1<0<m_2<\theta<m_3 
            \quad \text{and} \quad \beta > 0
\end{align}
\end{subequations}
Analogously to \eqref{eq:pertunit3rdTMGcasesAlways1} in 3rd-TMG, we then have
\begin{align}
  \label{eq:pertunit3rdGMGcasesAlways1}
\beta \, \theta \, m_1\, m_2\, m_3 < 0 \,.  
\end{align}
In order to check the extra conditions for non-perturbative unitarity of 3rd-GMG, we note that the expressions for $a_{\pm}$ given in \eqref{eq:apmGMG} can be rewritten with the help of \eqref{eq:Lambda} and \eqref{eq:ccpmGMG}, as:
 \begin{align}
   \label{eq:apmcmp}
   a_{\pm} = \mp \frac{2 G_{\mathrm{N}}}{3 \ell^2} c_{\mathrm{3rd-GMG}}^{\mp} \,.
 \end{align}
 Positivity of both $c^+_{\mathrm{3rd-GMG}}$ and $c^-_{\mathrm{3rd-GMG}}$ then boils down to
 \begin{align}
a_{-} > 0 \quad \text{and} \quad  a_+ < 0 \,,
 \end{align}
 or, by making use of \eqref{eq:apmGMG} to
 \begin{align}
   \beta \left(\ell \theta + 1 \right) \left(\ell m_1 + 1 \right) \left(\ell m_2 + 1\right) \left(\ell m_3 + 1 \right) & > 0\quad \text{and} \nonumber \\ \beta \left(\ell \theta - 1 \right) \left(\ell m_1 - 1 \right) \left(\ell m_2 - 1\right) \left(\ell m_3 - 1 \right) &> 0 \,.
 \end{align}
Now we conclude, as in the case of 3rd-TMG, that in 3rd-GMG perturbative unitarity implies $\beta\, \theta\, m_1\, m_2\, m_3<0$ (see \eqref{eq:pertunit3rdGMGcasesAlways1}), while non-perturbative unitarity additionally requires $\beta \, \theta\, m_1\, m_2\, m_3>0$.
Therefore, in 3rd-GMG, one also cannot tune the parameters to make it non-perturbatively unitary. As in the case of 3rd-TMG, it is still possible to have perturbative unitarity in each of the two cases given in \eqref{eq:pertunit3rdGMGcases}. In particular, one can find values of the 3rd-GMG parameters, so that the corresponding values of $\theta$ and $m_1$, $m_2$ and $m_3$ satisfy the inequalities given in \eqref{eq:pertunit3rdGMGcases}. Indeed, an example of numerical parameter values for each of these two cases is given by:
\begin{subequations}
  \label{eq:numex3rdGMG}
\begin{align}
    \text{Case 1:} &\qquad \lambda = -2\,,\quad  \sigma = -2\,,\quad  \tau = -1\,,\quad  \gamma = 1\,,\quad  \beta = 1 \,, \nonumber \\ & \qquad \Rightarrow \quad m_1 = -4.18\,, \quad m_2 = -1.06 \,, \quad m_3 = 2.11 \,, \quad \theta = -4.13\,, \quad \kappa = 0.06 \,, \\
    \text{Case 2:} &\qquad \lambda = -2\,,\quad  \sigma = -2\,,\quad  \tau = 1\,,\quad  \gamma = 1\,,\quad  \beta = 1 \,, \nonumber \\ & \qquad \Rightarrow \quad m_1 = -1.10\,, \quad m_2 = 2.01 \,, \quad m_3 = 4.22 \,, \quad \theta = 4.13\,, \quad \kappa = -0.06 \,.
\end{align}
\end{subequations}
The special case of 3rd-NMG, when $\gamma = 0$, can also exhibit perturbative unitarity, as the following numerical examples for each of the two cases \eqref{eq:pertunit3rdGMGcases} show:
\begin{subequations}
  \label{eq:numex3rdNMG}
\begin{align}
    \text{Case 1:} &\qquad \lambda = -2\,,\quad  \sigma = -2\,,\quad  \tau = -1\,,\quad  \gamma = 0\,,\quad  \beta = 1 \,, \nonumber \\ & \qquad \Rightarrow \quad m_1 = -4.19\,, \quad m_2 = -1.46 \,, \quad m_3 = 1.52 \,, \quad \theta = -4.13\,, \quad \kappa = 0.06 \,, \\
    \text{Case 2:} &\qquad \lambda = -2\,,\quad  \sigma = -2\,,\quad  \tau = 1\,,\quad  \gamma = 0\,,\quad  \beta = 1 \,, \nonumber \\ & \qquad \Rightarrow \quad m_1 = -1.52\,, \quad m_2 = 1.46 \,, \quad m_3 = 4.19 \,, \quad \theta = 4.13\,, \quad \kappa = -0.06 \,,
\end{align}
\end{subequations}
In the examples \eqref{eq:numex3rdGMG} and \eqref{eq:numex3rdNMG}, we have taken $\ell=1$ and have determined the corresponding values for $\kappa$ by solving \eqref{eq:Lambda}.

\section{Special points} \label{sec:specpoints}

Thus far, we have assumed that all eigenvalues of the mass matrix \eqref{eq:massmat3rdGMG} of 3rd-GMG are non-degenerate. When this is not the case, the diagonalization of the linearized 3rd-GMG Lagrangian, described in Section \ref{sec:lindiag}, breaks down, as is suggested by the vanishing of some of the coefficients \eqref{eq:abpmGMG}. Parameter values where degeneracies among the mass eigenvalues of \eqref{eq:massmat3rdGMG} occur, are called critical points. In Subsection \ref{ssec:critpoints}, we will argue in the context of AdS waves that, at critical points, 3rd-GMG exhibits so-called logarithmic solutions that hint towards a duality with logarithmic CFTs (log CFTs). We will classify all possible critical points, give their logarithmic solutions, and comment on the structure of their dual log CFTs. A similar discussion for 3rd-TMG is presented in Appendix \ref{app:crpt3rdtmg}. Critical points are not the only kind of points in parameter space, where special types of solutions can appear. Another example is merger points, which appear when the equations \eqref{eq:Lambda} and \eqref{eq:Lambda2}, whose roots determine the cosmological constants of maximally symmetric vacua of 3rd-GMG and 3rd-TMG, have repeated roots. As was noticed for NMG \cite{Bergshoeff:2009aq} and MMG \cite{Arvanitakis:2014yja}, three-dimensional higher-derivative gravity theories can exhibit Kaluza-Klein black hole solutions at merger points. For this reason, we will also discuss the possible merger points of 3rd-TMG and 3rd-GMG in Subsection \ref{ssec:mergerpoints}.

\subsection{Critical points of 3rd-GMG} \label{ssec:critpoints}

Critical points of 3rd-GMG are points in its parameter space where some of the roots of the quintic polynomial \eqref{eq:charpoly3rdGMG} are degenerate. At critical points, the equation of motion \eqref{eq:eomg} of 3rd-GMG has a special kind of exact solutions that are called logarithmic. For clarity (and simplicity), we choose to demonstrate such behaviour not among the solutions of linearized field equations around an AdS background, but among the solutions of exact field equations of the particular type of AdS waves with metric:
\begin{align}
  \label{eq:waveansatz}
  \rmd s^2 = \rmd \rho^2 + 2 \, \rme^{-2 m \rho} \, \rmd u \rmd v + h(u,\rho) \, \rmd u^2 \,,
\end{align}
where $m$ is a constant and $h(u,\rho)$ a yet-to-be-determined function. Note that for $h(u,\rho) = 0$, this is the metric of AdS$_3$ in the Poincar\'e patch. In what follows, we take the constant $m$ to be positive ($m>0$), so that the conformal boundary of AdS$_3$ is reached for $\rho \rightarrow - \infty$.  Let us also point out that general supersymmetric solutions of minimal supersymmetric extensions of TMG \cite{Gibbons:2008vi} and MMG  \cite{Deger:2024dbz} are of the type \eqref{eq:waveansatz}.

To explain what logarithmic solutions are and why they arise at critical points, we find the AdS wave solutions \eqref{eq:waveansatz} of 3rd-GMG and investigate their behaviour away from and at critical points. Using the Ansatz \eqref{eq:waveansatz} in the equation of motion \eqref{eq:eomg}, one finds that only its $(\rho,\rho)$, $(u,v)$ and $(u,u)$ components are not identically zero. The $(\rho,\rho)$ and $(u,v)$ components are satisfied, provided a condition that again takes the form of \eqref{eq:Lambda} holds, with:
\begin{align}
  \Lambda = -m^2 \qquad \Leftrightarrow \qquad m = \frac{1}{\ell} \,.
\end{align}
The $(u,u)$ component of the equation of motion reduces to a 5th-order differential equation that can be factorized as a product of five commuting 1st-order differential operators, acting on $h(u,\rho)$: 
\begin{align}
  \label{eq:facteqh}
  \left(\partial_\rho + m - m_1\right) \left(\partial_\rho + m - m_2\right) \left(\partial_\rho + m - m_3\right) \left(\partial_\rho + 2 m \right) \partial_\rho \, h(u,\rho) = 0 \,.
\end{align}
Here, $m_1$, $m_2$ and $m_3$, as expected, turn out to be the three roots of the cubic polynomial in square parentheses in \eqref{eq:charpoly3rdGMG}. Each of the five 1st-order operators that appear in \eqref{eq:facteqh} is thus of the form $\left(\partial_\rho + m - r_i\right)$, with $r_i$ ($i=1,\cdots,5$) a root of the quintic polynomial \eqref{eq:charpoly3rdGMG}. Away from critical points, none of the roots $r_i$ are repeated, and all 1st-order operators in \eqref{eq:facteqh} are different. Requiring that $h(u,\rho)$ is annihilated by each of these operators, then leads to five 1st-order differential equations, whose solutions, when added together, give the general solution of \eqref{eq:facteqh}:
\begin{align}
  \label{eq:gensolh}
  h(u,\rho) = f_1(u)\, \rme^{\rho (m_1 - m)} + f_2(u)\, \rme^{\rho (m_2 - m)} + f_3(u)\, \rme^{\rho (m_3 - m)} + f_{4}(u) \, \rme^{-2 m \rho} + f_{5}(u) \,, 
\end{align}
where $f_{1}(u)$, $f_{2}(u)$, $f_{3}(u)$, $f_{4}(u)$ and $f_{5}(u)$ are arbitrary functions of $u$. 

Away from critical points, the general solution \eqref{eq:gensolh} for $h(u,\rho)$ falls off towards the conformal boundary of AdS$_3$ at $\rho = - \infty$ in a manner that, for the modes that involve $f_{4}(u)$ and $f_{5}(u)$ is compatible with Brown-Henneaux boundary conditions. This fall-off behaviour is different at critical points in the parameter space of 3rd-GMG, where some of the roots $r_i$ of \eqref{eq:charpoly3rdGMG} coincide. To see this, let us denote the distinct roots by $R_I$, with $I = 1,\cdots,n$, and their multiplicities by $n_I$ (so that $\sum_{I = 1}^n n_I = 5$). The equation \eqref{eq:facteqh} can then be rewritten as:
\begin{align}
  \label{eq:facteqh2}
  \left[\prod_{I=1}^n \left(\partial_\rho + m - R_I\right)^{n_I}\right]\, h(u,\rho) = 0 \,.
\end{align}
and the general solution for $h(u,\rho)$ that solves this equation is given by
\begin{align}
  \label{eq:gensolh2}
  h(u,\rho) &= \sum_{I=1}^{n} \sum_{\alpha=0}^{n_I - 1} f_{I,\alpha}(u) \, \rho^{\alpha} \, \rme^{\rho \left(R_I - m \right)} \,,
\end{align}
with $f_{I,\alpha}(u)$ arbitrary functions of $u$. Note that under the action of the differential operator $\left(\partial_\rho + m - R_I\right)$, the solutions $\rho^{\alpha}\, \rme^{\rho \left(R_I - m\right)}$, where $\alpha$ is an integer smaller than $n_I$, transform to each other as follows:
  \begin{align}
   & \rho^{n_I - 1} \, \rme^{\rho(R_I - m)} \quad \xrightarrow{\partial_\rho + m - R_I} \quad \rho^{n_I - 2} \, \rme^{\rho(R_I - m)} \quad \xrightarrow{\partial_\rho + m - R_I} \quad \cdots \quad \xrightarrow{\partial_\rho + m - R_I} \quad \rho \, \rme^{\rho(R_I - m)} \nonumber \\ &  \xrightarrow{\partial_\rho + m - R_I} \quad \rme^{\rho(R_I - m)} \quad \xrightarrow{\partial_\rho + m - R_I} \quad 0 \,,
  \end{align}
so that all functions $f_{I,\alpha}(u) \, \rho^{\alpha}\, \rme^{\rho \left(R_I - m\right)}$ are indeed annihilated by the operator $\left(\partial_\rho + m - R_I\right)^{n_I}$. For $\alpha > 0$, the solutions $\rho^{\alpha} \, \rme^{\rho \left(R_I - m\right)}$ have a different asymptotic fall-off behaviour than the ones of \eqref{eq:gensolh}. They are referred to as `logarithmic solutions', because their fall-off towards the AdS$_3$ boundary exhibits logarithmic singularities in Fefferman-Graham coordinates. In what follows, we will refer to $\rho^{\alpha} \, \rme^{\rho \left(R_I - m\right)}$, for $\alpha > 0$, as a logarithmic partner (or more precisely: the $\alpha$-th logarithmic partner) of $\rme^{\rho \left(R_I - m\right)}$. 

The appearance of logarithmic solutions at critical points in the parameter spaces of three-dimensional higher-derivative massive gravity theories was first observed in TMG in \cite{Grumiller:2008qz}. It was subsequently noted that it is possible to relax the Brown-Henneaux boundary conditions to develop a holographic dictionary that includes these solutions and that gravity theories with such relaxed boundary behaviour should be dual to log CFTs \cite{Grumiller:2008es,Grumiller:2013at,Grumiller:2009sn}. In particular, the holographic principle dictates that the solutions $\rme^{\rho (R_I - m)}$, $\rho\, \rme^{\rho (R_I - m)}$, $\rho^2\, \rme^{\rho (R_I - m)}$, $\cdots$, $\rho^{n_I-1}\, \rme^{\rho (R_I - m)}$ are dual to a primary field $\psi$ and its so-called logarithmic partner operators $\psi^{\text{log}}$, $\psi^{\text{log}^2}$, $\cdots$, $\psi^{\text{log}^{n_I-1}}$ in a two-dimensional log CFT. The Hamiltonian of this log CFT is not diagonalizable. Instead, the operators $\psi$, $\psi^{\text{log}}$, $\psi^{\text{log}^2}$, $\cdots$, $\psi^{\text{log}^{n_I-1}}$ constitute a Jordan cell of rank-$n_I$ in the Jordan decomposition of the log CFT Hamiltonian. 
  
In what follows, we will classify and characterize all possible critical points in the parameter space of 3rd-GMG. We will also give the logarithmic solutions that appear at these points and indicate what types of log CFT Jordan cells they are dual to. For brevity, we will denote the coefficients of the cubic polynomial in square parentheses in \eqref{eq:charpoly3rdGMG} by $B$, $C$ and $D$, i.e., the cubic polynomial whose roots are given by $m_1$, $m_2$ and $m_3$ will be denoted by:
\begin{align}
  \label{eq:cubicBCD}
  & x^3 + B x^2 + C x + D \,, \qquad \qquad \qquad \text{with} \nonumber\\
  & B = - \left(\frac{\gamma}{\beta} + \theta \right) \,, \qquad C = \frac{\Lambda}{2} + \frac{\sigma + \gamma \theta}{\beta} \,, \qquad
  D = - \left(\frac{\Lambda}{2}\theta + \frac{\sigma \theta + \tau}{\beta} \right) \,. 
\end{align}
We will furthermore use the notation $\Delta$ for the discriminant of this cubic polynomial:
\begin{align}
  \Delta \equiv (m_1 - m_2)^2 (m_1 - m_3)^2 (m_2 - m_3)^2 = B^2 C^2 - 4 C^3 - 4 B^3 D - 27 D^2 + 18 B C D \,.
\end{align}
In what follows, we will assume that $\Delta \geq 0$, so that $m_1$, $m_2$ and $m_3$ are real.

Classifying all critical points of 3rd-GMG amounts to enumerating all possible ways in which roots of \eqref{eq:charpoly3rdGMG} can coincide. Referring to $m_1$, $m_2$ and $m_3$ collectively as `the mass eigenvalues', we can distinguish the following critical points in the parameter space of 3rd-GMG.
\begin{enumerate}[wide, label= {\textbf{{\underline{Case \arabic*.}}}}:, labelwidth=!, labelindent=0pt]
\item Critical points at which only 2 of the mass eigenvalues coincide and no mass eigenvalue is equal to $\pm m$, e.g.:
  \begin{align}
    m_1 = m_2 = M \neq \pm m \ \ \text{with furthermore} \ \ m_3 \neq M \ \ \text{and} \ \ m_3 \neq \pm m \,.
  \end{align}
  This happens for parameter values that obey
  \begin{align}
    \Delta = 0 \qquad \qquad \text{and} \qquad \qquad B^2 - 3 C \neq 0 \,.
  \end{align}
  The double root $M$ and single root $m_3$ of the cubic polynomial \eqref{eq:cubicBCD} are then explicitly given by
  \begin{align}
    M &= \frac{9 D - B C}{2 (B^2 - 3 C)} \,, \qquad \qquad m_3 = \frac{4 B C - 9 D - B^3}{B^2 - 3 C} \,.
  \end{align}
  In this case, the equation \eqref{eq:facteqh2} for $h(u,\rho)$ becomes
  \begin{align}
    \left(\partial_\rho + m - M\right)^2 \left(\partial_\rho + m - m_3\right) \left(\partial_\rho + 2 m \right) \partial_\rho\, h(u,\rho) = 0 \,,
  \end{align}
  and has
  \begin{align}
    h(u,\rho) &= f_{1,0}(u)\, \rme^{\rho (M - m)} + f_{1,1}(u)\, \rho\, \rme^{\rho (M - m)} + f_3(u)\, \rme^{\rho (m_3 - m)} + f_{4}(u)\, \rme^{-2 m \rho} + f_{5}(u) \,, 
  \end{align}
  as its most general solution. The appearance of a logarithmic partner solution $\rho\, \rme^{\rho (M - m)}$ of $\rme^{\rho (M - m)}$ indicates that the Hamiltonian of the log CFT, which is expected to be dual to 3rd-GMG at these critical points, acquires a Jordan cell of rank-2.
  \item Critical points at which the 3 mass eigenvalues coincide and are not equal to $\pm m$, i.e.:
  \begin{align}
    m_1 = m_2 = m_3 = M \neq \pm m \,.
  \end{align}
  This happens for parameter values that obey
  \begin{align}
     \Delta = 0 \quad  \text{and} \quad  B^2 - 3 C =  0 \quad \text{or equivalently} \quad
     9 D - B C = 0 \quad  \text{and} \quad  B^2 - 3 C = 0 \,.
  \end{align}
  The triple root $M$ of the cubic polynomial \eqref{eq:cubicBCD} is now explicitly given by
  \begin{align}
    M &= - \frac{B}{3} \,.
  \end{align}
  In this case, the equation \eqref{eq:facteqh2} for $h(u,\rho)$ becomes
  \begin{align}
    \left(\partial_\rho + m - M\right)^3  \left(\partial_\rho + 2 m \right) \partial_\rho\, h(u,\rho) = 0 \,,
  \end{align}
  and its most general solution is given by
  \begin{align}
    h(u,\rho) &= f_{1,0}(u)\, \rme^{\rho (M - m)} + f_{1,1}(u)\, \rho\, \rme^{\rho (M - m)} + f_{1,2}(u)\, \rho^2\, \rme^{\rho (M - m)} + f_{4}(u)\, \rme^{-2 m \rho} + f_{5}(u) \,.
  \end{align}
At these critical points, the solution $\rme^{\rho (M - m)}$ is accompanied by two logarithmic partners $\rho\, \rme^{\rho (M - m)}$ and $\rho^2\, \rme^{\rho (M - m)}$. As a consequence, the Hamiltonian of the dual log CFT contains a rank-3 Jordan cell in its Jordan decomposition.
\item Critical points at which one of the mass eigenvalues is equal to $\pm m$ and the remaining two values are distinct and not equal to $\pm m$, e.g.:
  \begin{align}
    m_1 = \pm m \,, \qquad m_2 \neq m_3 \,, \qquad m_2, \,  m_3 \neq \pm m \,.
  \end{align}
  At such critical points, the parameter values of 3rd-GMG have to obey the constraint:
  \begin{align}
    \label{eq:critpoint3pars}
    D \pm m C + m^2 \left(B \pm m\right) = 0 \,.
  \end{align}
  The two distinct mass eigenvalues $m_2$ and $m_3$ are given by:
  \begin{align}
    m_{2} &= -\frac{1}{2} \left(B \pm m \right) + \frac12 \sqrt{\left(B \pm m \right)^2 - 4 \left[C \pm m \left(B \pm m \right)\right]} \,, \nonumber \\
    m_{3} &= -\frac{1}{2} \left(B \pm m \right) - \frac12 \sqrt{\left(B \pm m \right)^2 - 4 \left[C \pm m \left(B \pm m \right)\right]} \,,        
  \end{align}
  Note that $\Delta \geq 0$ and \eqref{eq:critpoint3pars} imply that $(B \pm m)^2 - 4 (C \pm m (B \pm m)) \geq 0$, so that $m_2$ and $m_3$ are guaranteed to be real. For $m_2$ and $m_3$ to be distinct, one then furthermore needs that
  \begin{align}
    \left(B \pm m\right)^2 \neq 4 \left[C \pm m \left(B \pm m \right)\right] \,.
  \end{align}
  In case $m_1 = m$, the equation \eqref{eq:facteqh2} for $h(u,\rho)$ becomes
  \begin{align}
    \left(\partial_\rho + m - m_2\right) \left(\partial_\rho + m - m_3\right) \left(\partial_\rho + 2 m \right) \partial_\rho^2 \,  h(u,\rho) = 0 \,,
  \end{align}
  with
  \begin{align}
    \label{eq:crit3sol1}
    h(u,\rho) &= f_2(u) \, \rme^{\rho (m_2 - m)} + f_3(u) \, \rme^{\rho (m_3 - m)} + f_{4}(u) \, \rme^{-2 m \rho} + f_{5,0}(u) + f_{5,1}(u) \, \rho  \,, 
  \end{align}
  as the most general solution, whereas for $m_1 = -m$, the function $h(u,\rho)$ obeys the following equation
  \begin{align}
    \left(\partial_\rho + m - m_2\right) \left(\partial_\rho + m - m_3\right) \left(\partial_\rho + 2 m \right)^2 \partial_\rho \, h(u,\rho) = 0 \,,
  \end{align}
  whose general solution is given by
  \begin{align}
    \label{eq:crit3sol2}
    h(u,\rho) &= f_2(u) \, \rme^{\rho (m_2 - m)} + f_3(u)\, \rme^{\rho (m_3 - m)} + f_{4,0}(u) \, \rme^{-2 m \rho} + f_{4,1}(u) \, \rho\, \rme^{-2 m \rho}  + f_{5}(u) \,.
  \end{align}
Both \eqref{eq:crit3sol1} and \eqref{eq:crit3sol2} contain one logarithmic solution, so that we expect that the Hamiltonian of the dual log CFT features a rank-2 Jordan cell. This is similar to \textbf{Case 1.}~above. However, unlike that case, here we find that one of the central charges of the dual CFT vanishes. Indeed, from \eqref{eq:apmcmp} and \eqref{eq:apmGMG}, we see that
  \begin{align}
    \text{for } m_1 = m \ &: \ c^-_{\mathrm{3rd-GMG}} = 0 \ \ \text{and} \ \ c^+_{\mathrm{3rd-GMG}} \neq 0 \,, \nonumber \\ \text{for } m_1 = -m \ &: \ c^+_{\mathrm{3rd-GMG}} = 0 \ \ \text{and} \ \ c^-_{\mathrm{3rd-GMG}} \neq 0 \,. \nonumber
  \end{align}
\item Critical points at which one of the mass eigenvalues is equal to $\pm m$ and the remaining two values coincide but are not equal to any of $\pm m$, e.g.:
  \begin{align}
    m_1 = \pm m \,, \qquad \qquad m_2 = m_3 = M \neq \pm m \,.
  \end{align}
  For these critical points, the parameter values of 3rd-GMG satisfy the following constraints:
  \begin{align}
    D \pm m C + m^2 \left(B \pm m\right) = 0 \,, \qquad \qquad \left(B \pm m\right)^2 - 4 \left[C \pm m \left(B \pm m \right)\right] = 0\,,
  \end{align}
  and the mass $M$ is given by
  \begin{align}
    M = -\frac{1}{2} \left(B \pm m \right) \,.
  \end{align}
  In case $m_1 = m$, the equation \eqref{eq:facteqh2} for $h(u,\rho)$ becomes
  \begin{align}
    \left(\partial_\rho + m - M\right)^2  \left(\partial_\rho + 2 m \right) \partial_\rho^2 \, h(u,\rho) = 0 \,,
  \end{align}
  with
  \begin{align}
    h(u,\rho) &= f_{2,0}(u)\, \rme^{\rho (M - m)} + f_{2,1}(u)\, \rho\, \rme^{\rho (M - m)} + f_{4}(u) \, \rme^{-2 m \rho} + f_{5,0}(u) + f_{5,1}(u)\, \rho  \,, 
  \end{align}
  as most general solution, whereas for $m_1 = -m$, the function $h(u,\rho)$ obeys the following equation
  \begin{align}
    \left(\partial_\rho + m - M\right)^2  \left(\partial_\rho + 2 m \right)^2 \partial_\rho \, h(u,\rho) = 0 \,,
  \end{align}
  whose general solution is given by
  \begin{align}
    h(u,\rho) &= f_{2,0}(u)\, \rme^{\rho (M - m)} + f_{2,1}(u) \, \rho\, \rme^{\rho (M - m)} + f_{4,0}(u) \rme^{-2 m \rho} + f_{4,1}(u) \, \rho\, \rme^{-2 m \rho}  + f_{5}(u) \,.
  \end{align}
  In both cases, there are two different solutions that come with a single logarithmic partner: $\rme^{\rho\left(M-m\right)}$ acquires the logarithmic partner $\rho\, \rme^{\rho\left(M - m\right)}$, and additionally, when $m_1 = m$, $f_{5,0}(u)$ is partnered with $f_{5,1}(u) \, \rho$, whereas when $m_1 = -m$, $\rme^{-2 m \rho}$ gets $\rho\, \rme^{-2 m \rho}$ as a logarithmic partner. One thus expects that the Hamiltonian of the dual log CFT exhibits two Jordan cells of rank-2.  As in the previous case, we have that one of the central charges is zero, i.e., we have
  \begin{align}
    \text{for } m_1 = m \ &: \ c^-_{\mathrm{3rd-GMG}} = 0 \ \ \text{and} \ \ c^+_{\mathrm{3rd-GMG}} \neq 0 \,, \nonumber \\ \text{for } m_1 = -m \ &: \ c^+_{\mathrm{3rd-GMG}} = 0 \ \ \text{and} \ \ c^-_{\mathrm{3rd-GMG}} \neq 0 \,. \nonumber
  \end{align}
\item Critical points at which two of the mass eigenvalues become equal, and also equal to $m$ (or $-m$), while the remaining one is not equal to any of $\pm m$, e.g.:
  \begin{align}
    m_1 = m_2 = \pm m \,, \qquad \qquad m_3 = M \neq \pm m \,.
  \end{align}
  The region in the parameter space of 3rd-GMG that these critical points correspond to, is characterized by the following two equations:
  \begin{align}
    C - m^2 \pm 2 m (B \pm 2 m) = 0 \,, \qquad \qquad D - m^2 (B \pm 2 m) = 0 \,.
  \end{align}
  In this parameter region, the mass eigenvalue $M$ is given by
  \begin{align}
    M = - B \mp 2 m \,.
  \end{align}
  The requirement that $M$ is not equal to $m$ or $-m$ is then equivalent to $B \neq -3 m$ or $B \neq - m$, when $m_1 = m_2 = m$, and $B \neq 3m $ or $B \neq m$, when $m_1 = m_2 = -m$. 
  For $m_1 = m_2 = m$, the differential equation \eqref{eq:facteqh2} that determines the function $h(u,\rho)$ is given by:
  \begin{align}
  \left(\partial_\rho + m - M\right) \left(\partial_\rho + 2 m \right) \partial_\rho^3 \, h(u,\rho) = 0 \,,
  \end{align}
  and has the following solution:
  \begin{align}
    h(u,\rho) &= f_3(u)\, \rme^{\rho(M-m)} + f_{4}(u) \, \rme^{-2 m \rho} + f_{5,0}(u) + f_{5,1}(u)\, \rho + f_{5,2}(u) \, \rho^2 \,.
  \end{align}
    For $m_1 = m_2 = -m$, on the other hand, the differential equation \eqref{eq:facteqh2} becomes:
  \begin{align}
  \left(\partial_\rho + m - M\right) \left(\partial_\rho + 2 m \right)^3 \partial_\rho\, h(u,\rho) = 0 \,,
  \end{align}
  leading to the following solution for $h(u,\rho)$:
  \begin{align}
    h(u,\rho) &= f_3(u) \, \rme^{\rho(M-m)} + f_{4,0}(u) \, \rme^{-2 m \rho} + f_{4,1}(u)\, \rho \, \rme^{-2 m \rho} + f_{4,2}(u) \, \rho^2\, \rme^{-2 m \rho}  + f_{5}(u)  \,.
  \end{align}
In both cases, there is a solution that is accompanied with two logarithmic partners, so that the Hamiltonian of the dual log CFT should contain a rank-3 Jordan cell. This is similar to \textbf{Case 2.}~above. However, whereas in \textbf{Case 2.}~both central charges are non-zero, here we find that  one of the central charges vanishes:
  \begin{align}
    \text{for } m_1 = m_2 = m \ &: \ c^-_{\mathrm{3rd-GMG}} = 0 \ \ \text{and} \ \ c^+_{\mathrm{3rd-GMG}} \neq 0 \,, \nonumber \\ \text{for } m_1 = m_2 = -m \ &: \ c^+_{\mathrm{3rd-GMG}} = 0 \ \ \text{and} \ \ c^-_{\mathrm{3rd-GMG}} \neq 0 \,. \nonumber
  \end{align}
\item Critical points at which one mass eigenvalue becomes equal to $m$, another one equal to $-m$, while the remaining one is not equal to $\pm m$, e.g.:
  \begin{align}
    m_1 = m \,, \qquad \quad m_2 = -m \,, \qquad \quad m_3 = M \neq \pm m \,.
  \end{align}
The parameters of 3rd-GMG then satisfy the equations:
\begin{align}
  C + m^2 = 0 \,, \qquad \qquad D + B m^2 = 0 \,.
\end{align}
Since in this case the mass eigenvalue $M$ is given by:
\begin{align}
  M = - B \,,
\end{align}
we furthermore require that at these critical points, one has that
\begin{align}
  B \neq \mp m \,.
\end{align}
The function $h(u,\rho)$ now obeys the following differential equation
\begin{align}
  \left(\partial_\rho + m - M\right) \left(\partial_\rho + 2 m \right)^2 \partial_\rho^2 \, h(u,\rho) = 0 \,,
\end{align}
and is given by
 \begin{align}
    h(u,\rho) &= f_3(u)\, \rme^{\rho(M-m)} + f_{4,0}(u)\, \rme^{-2 m \rho} + f_{4,1}(u)\, \rho \, \rme^{-2 m \rho} + f_{5,0}(u) + f_{5,1}(u) \, \rho \,.
 \end{align}
 Like in \textbf{Case 4.}, there are now two different solutions that each acquire a single logarithmic partner. As such, the Hamiltonian of the dual log CFT is expected to exhibit two rank-2 Jordan cells. However, unlike what happened in \textbf{Case 4.}, we now find that both central charges are zero:
\begin{align}
  c^\pm_{\mathrm{3rd-GMG}} = 0 \,,
\end{align}
as can be inferred from \eqref{eq:apmcmp} and \eqref{eq:apmGMG}.
\item Critical points at which two mass eigenvalues become equal, and also equal to $\pm m$, and the remaining one coincides with $\mp m$, e.g.:
  \begin{align}
    m_1 = m_2 = \pm m \,, \qquad \qquad m_3 = \mp m \,.
  \end{align}
  These critical points occur in the region of the parameter space of 3rd-GMG that is defined by the equations:
  \begin{align}
    B \pm m = 0 \,, \qquad \quad C + m^2 = 0 \,, \qquad \quad D \mp m^3 = 0 \,.
  \end{align}
  The function $h(u,\rho)$ now satisfies the equation:
  \begin{align}
    \left(\partial_\rho + 2 m\right)^2 \partial_\rho^3\, h(u,\rho) = 0 \,, \qquad \text{or} \qquad \left(\partial_\rho + 2 m\right)^3 \partial_\rho^2\, h(u,\rho) = 0 \,.
  \end{align}
  The general solution for $h(u,\rho)$ is then given by:
  \begin{align}
    h(u,\rho) &= f_{4,0}(u) \, \rme^{-2 m \rho} + f_{4,1}(u) \, \rho \, \rme^{-2 m \rho} + f_{5,0}(u) + f_{5,1}(u) \, \rho + f_{5,2}(u) \, \rho^2  \,, \qquad \text{or} \nonumber \\
    h(u,\rho) &= f_{4,0}(u) \, \rme^{-2 m \rho} + f_{4,1}(u) \, \rho \, \rme^{-2 m \rho} + f_{4,2}(u) \, \rho^2 \, \rme^{-2 m \rho} + f_{5,0}(u) + f_{5,1}(u) \, \rho   \,.
  \end{align}
 In both cases, there is a solution that acquires a single logarithmic partner, and another one that is accompanied by two logarithmic partners. This structure indicates the appearance of two Jordan cells, of ranks two and three, in the Hamiltonian of the dual log CFT. As in the previous case, both central charges vanish:
  \begin{align}
    c^\pm_{\mathrm{3rd-GMG}} = 0 \,.
  \end{align}
\item Critical points at which all three mass eigenvalues become equal to the same value $\pm m$:
  \begin{align}
    m_1 = m_2 = m_3 = \pm m \,.
  \end{align}
  At such critical points, the parameters of 3rd-GMG satisfy:
  \begin{align}
    B \pm 3 m = 0 \,, \qquad \qquad C - 3 m^2 = 0 \,, \qquad \qquad D \pm m^3 = 0 \,.
  \end{align}
  The differential equation that is obeyed by function $h(u,\rho)$ is given by:
  \begin{align}
    \left(\partial_\rho + 2 m\right) \partial_\rho^4\, h(u,\rho) = 0 \,, \qquad \text{or} \qquad \left(\partial_\rho + 2 m\right)^4 \partial_\rho\, h(u,\rho) = 0 \,,
  \end{align}
  with the general solution:
  \begin{align}
        h(u,\rho) &= f_{4}(u) \, \rme^{-2 m \rho} + f_{5,0}(u) + f_{5,1}(u) \, \rho + f_{5,2}(u) \, \rho^2 + f_{5,3}(u)\, \rho^3   \,, \qquad \text{or} \nonumber \\
    h(u,\rho) &=  f_{4,0}(u) \, \rme^{-2 m \rho} + f_{4,1}(u) \, \rho \, \rme^{-2 m \rho} + f_{4,2}(u) \, \rho^2 \, \rme^{-2 m \rho} + f_{4,3}(u)\, \rho^3 \, \rme^{-2 m \rho} + f_{5}(u) \,.
  \end{align}
 For these critical points, there is one solution that is accompanied by three logarithmic partners, and one thus expects that the Hamiltonian of the dual log CFT has a Jordan cell of rank-4. One also finds that only one of the central charges of the dual CFT vanishes:
  \begin{align}
    \text{for } m_1 = m_2 = m_3 =  m \ &: \ c^-_{\mathrm{3rd-GMG}} = 0 \ \ \text{and} \ \ c^+_{\mathrm{3rd-GMG}} \neq 0 \,, \nonumber \\ \text{for } m_1 = m_2 = m_3 = -m \ &: \ c^+_{\mathrm{3rd-GMG}} = 0 \ \ \text{and} \ \ c^-_{\mathrm{3rd-GMG}} \neq 0 \,. \nonumber
  \end{align}
\end{enumerate}

The presence of logarithmic solutions that are dual to logarithmic operators in Jordan cells renders 3rd-GMG at critical points and their dual log CFTs non-unitary. Logarithmic CFTs have nevertheless found applications in a variety of contexts, in which non-unitarity is a feature and not a bug, such as two-dimensional turbulence, percolation and systems with (quenched) disorder. At critical points, 3rd-GMG thus has the potential to yield new gravity duals for such phenomena. Apart from this, one can also wonder whether it is possible to construct unitary theories of quantum gravity from 3rd-GMG at critical points. In this regard, it is useful to note that there is a possibility that this can be done by defining the gravity theory with boundary conditions that do not retain the logarithmic solutions. This has, for instance, been considered for the critical point of TMG, defined with Brown-Henneaux boundary conditions, in \cite{Li:2008dq,Maloney:2009ck}. This theory has been called `chiral', since one of the two central charges of the dual CFT vanishes, while the other one is positive. It has been argued that this chiral gravity theory can possibly be dual to a unitary, holomorphic CFT. Above we found 4 cases for 3rd-GMG, namely \textbf{Case 3.}, \textbf{Case 4.}, \textbf{Case 5.}~and \textbf{Case 8.}, (and two cases for 3rd-TMG, namely \textbf{Case 2.}~and \textbf{Case 4.}~in Appendix \ref{app:crpt3rdtmg}) where one of the two central charges vanishes. It would be interesting to check whether any of these critical points can yield new examples of chiral gravity theories. Doing this would entail verifying the absence of negative energies in the spectrum of the perturbative excitations and black hole solutions that obey Brown-Henneaux boundary conditions. We leave this for future work (see \cite{Porrati:2025uya} for a related study in MMG).
Furthermore, we have also found 2 cases in 3rd-GMG, namely \textbf{Case 6.}~and \textbf{Case 7.}, and one case in 3rd-TMG, namely \textbf{Case 3.}~in Appendix \ref{app:crpt3rdtmg}), where both central charges vanish. This is in analogy to what happens for the critical point of NMG. In \cite{Grumiller:2009sn}, it has been argued that, at the critical point of NMG, the role of the central charges in measuring the number of degrees of freedom is played by two so-called ``new anomalies'' that are both positive in a region of parameter space. It would be interesting to check whether similar conclusions can be drawn for the critical points of 3rd-TMG and 3rd-GMG where both central charges vanish.

\subsection{Merger points of 3rd-TMG and 3rd-GMG} \label{ssec:mergerpoints}

As we saw at the beginning of Section \ref{sec:lindiag}, in 3rd-TMG and 3rd-GMG the values of the cosmological constants of maximally symmetric vacua are determined as the roots of a quadratic equation \eqref{eq:Lambda2} and a quartic one \eqref{eq:Lambda}. Generically, one thus finds that 3rd-TMG and 3rd-GMG have two and four distinct maximally symmetric vacua, respectively. For special parameter values however, 3rd-TMG and 3rd-GMG feature fewer maximally symmetric vacua, due to the fact that some of the roots of \eqref{eq:Lambda2} and \eqref{eq:Lambda} coincide. These parameter values are called ``merger points''. Their significance stems from the fact that at merger points, three-dimensional massive higher-derivative gravity theories typically exhibit new solutions. This was noticed first in \cite{Bergshoeff:2009aq}, where it was found that NMG at merger points has static, asymptotically (A)dS black hole solutions, whose near-horizon geometry is (A)dS$_2 \times S^1$ and that are no longer NMG solutions away from merger points. The same solutions were also found in MMG, again only at merger points \cite{Arvanitakis:2014yja}, and other such examples were obtained in \cite{Deger:2015wpa, Sarioglu:2019uxv}. Here, we will determine all merger points of 3rd-TMG and 3rd-GMG, leaving a discussion of solutions at these points for future work.

Let us first consider the case of 3rd-TMG, i.e., $\beta = 0$. The possible cosmological constants $\Lambda$ of maximally symmetric vacua of 3rd-TMG are found as the roots of the quadratic equation \eqref{eq:Lambda2}, which can be written out as:
\begin{align}
  \label{eq:Lambda2expanded}
  \sigma^2 \Lambda^2 + \left( 4 \tau^2 - 6 \sigma \lambda \right) \Lambda + 9 \lambda^2 + \frac{4 \tau^3}{\kappa} = 0 \,.
\end{align}
This is the same equation that is satisfied by the cosmological constant in MMG \cite{Deger:2023eah}, 
so that 3rd-TMG has the same merger points as MMG. These are obtained by requiring that the discriminant of \eqref{eq:Lambda2expanded} is zero, so that it has two repeated roots. This gives the following condition:
\begin{align}
  1 - 3 \sigma \frac{\lambda}{\tau^2} - \frac{\sigma^2}{\kappa \tau} = 0 \,.
\end{align}
At these merger points, the unique solution of \eqref{eq:Lambda2expanded} is given by:
\begin{align}
  \Lambda_{\text{merger}}^{\text{3rd-TMG}} &= - \frac{\tau}{\kappa} \left(1 + \frac{\kappa \tau}{\sigma^2}\right) \,.
\end{align}

When $\beta \neq 0$, writing out \eqref{eq:Lambda} gives the following quartic equation for the cosmological constant $\Lambda$ of maximally symmetric vacua of 3rd-GMG:
\begin{align}
  \label{eq:Lambdaquarticeq}
  \Lambda^4 + \frac{8 \sigma}{\beta} \Lambda^3 - \frac{8}{\beta^2} \left(3 \lambda \beta - 2 \sigma^2 \right) \Lambda^2 + \frac{1}{\beta^2} \left(64 \tau^2 - 96 \sigma \lambda \right) \Lambda + \frac{16}{\kappa \beta^2} \left(9 \kappa \lambda^2 + 4 \tau^3\right) = 0 \,.
\end{align}
Note that the constant $\gamma$ does not appear in this equation since the Cotton tensor vanishes automatically on Einstein backgrounds. Hence, the analysis below is also valid for 3rd-NMG, for which $\gamma=0$.
Let us denote the 4 roots of this equation by $\Lambda_1$, $\Lambda_2$, $\Lambda_3$ and $\Lambda_4$. The general formula for the roots is too complicated to present here. However, to analyze repeated roots, Vieta relations are enough:
\begin{subequations}
  \label{eq:Vietaquartic}
\begin{align}
  & \Lambda_1 + \Lambda_2 + \Lambda_3 + \Lambda_4 = - \frac{8\sigma}{\beta} \,, \label{eq:Vietaquartic1} \\
  & \Lambda_1 \Lambda_2 + \Lambda_1 \Lambda_3 + \Lambda_1 \Lambda_4 + \Lambda_2 \Lambda_3 + \Lambda_2 \Lambda_4 + \Lambda_3 \Lambda_4 = - \frac{8}{\beta^2} \left(3 \lambda \beta - 2 \sigma^2 \right) \,, \label{eq:Vietaquartic2} \\
  & \Lambda_1 \Lambda_2 \Lambda_3 + \Lambda_1 \Lambda_2 \Lambda_4 + \Lambda_1 \Lambda_3 \Lambda_4 + \Lambda_2 \Lambda_3 \Lambda_4 = - \frac{1}{\beta^2} \left(64 \tau^2 - 96 \sigma \lambda \right) \,, \label{eq:Vietaquartic3} \\
  & \Lambda_1 \Lambda_2 \Lambda_3 \Lambda_4 = \frac{16}{\kappa \beta^2} \left(9 \kappa \lambda^2 + 4 \tau^3 \right) \,. \label{eq:Vietaquartic4}
\end{align}
\end{subequations}
Starting from these relations, one can show that it is impossible to have two pairs of doubly repeated cosmological constants in 3rd-GMG. Indeed, suppose (without loss of generality) that
\begin{align}
  \label{eq:Lambda2double}
  \Lambda_1 = \Lambda_2 \,, \qquad \text{and} \qquad  \Lambda_3 = \Lambda_4\,.
\end{align}
The first three Vieta relations \eqref{eq:Vietaquartic1}, \eqref{eq:Vietaquartic2} and \eqref{eq:Vietaquartic3} then simplify to:
\begin{align}
  \label{eq:VietaLambda2double1}
  \Lambda_1 + \Lambda_3 = - \frac{4 \sigma}{\beta}\,,  \left(\Lambda_1 + \Lambda_3\right)^2 + 2 \Lambda_1 \Lambda_3 = - \frac{24\lambda}{\beta} +  \frac{16\sigma^2}{\beta^2} \,,  \Lambda_1 \Lambda_3 \left(\Lambda_1 + \Lambda_3 \right) = - \frac{32\tau^2}{\beta^2} +  \frac{48\sigma \lambda}{\beta^2} \,.
\end{align}
Using the two relations  to eliminate $\Lambda_1 + \Lambda_3$ and $\Lambda_1 \Lambda_3$ from the third, one sees that the latter becomes:
\begin{align}
  \frac{\tau^2}{\beta^2} = 0 \,.
\end{align}
Since $\beta \neq 0$ is finite, one is thus led to $\tau = 0$, which contradicts the fact that $\tau$ has to be non-zero in 3rd-GMG. Note that we did not require $\Lambda_1$ and $\Lambda_3$ to be different, so the above argument also shows that, in 3rd-GMG, it is not possible that all roots of \eqref{eq:Lambdaquarticeq} be repeated.

The only possibilities for merger points are thus the cases in which \eqref{eq:Lambdaquarticeq} has two distinct roots, one of which is a triple root, or three distinct roots, one of which is a double root. The latter case does not lend itself to a neat analytic treatment of the possible cosmological constant values and characterization of the corresponding region in the parameter space of 3rd-GMG. There do however exist parameter values that realize this case, as is shown by the following two numerical examples:
\begin{subequations}
\begin{align}
    \text{Example 1:} &\qquad \lambda = \frac{2}{3}\,,\quad  \sigma = -1\,,\quad  \tau = 1\,,\quad  \beta = 4 \,,\quad  \kappa = -\frac12 \,, \nonumber \\ & \qquad \qquad \Rightarrow \quad \Lambda_1 = \Lambda_2 = 1 \,, \quad \Lambda_3 = -2 \,, \quad \Lambda_4 = 2 \,, \\
    \text{Example 2:} &\qquad \lambda = -\frac{1}{2}\,,\quad  \sigma = 3 \,,\quad  \tau = 1 \,,\quad \beta = 2\,, \quad \kappa = \frac{4}{3} \,,\nonumber \\ & \qquad \qquad \Rightarrow \quad \Lambda_1 = \Lambda_2 = -1 \,, \quad \Lambda_3 = - 7 \,, \quad \Lambda_4 = - 3 \,.
\end{align}
\end{subequations}
The case in which only three of the roots of \eqref{eq:Lambdaquarticeq} coincide can be treated analytically. Without loss of generality, we choose $\Lambda_2$, $\Lambda_3$ and $\Lambda_4$ for the three repeated roots, i.e., we have
\begin{align}
  \Lambda_2 = \Lambda_3 = \Lambda_4 \,, \qquad \qquad \Lambda_1 \neq \Lambda_2 \,.
\end{align}
Setting $\Lambda_3$ and $\Lambda_4$ equal to $\Lambda_2$ in the Vieta relations \eqref{eq:Vietaquartic}, one finds after some algebraic manipulations that the resulting equations can be rewritten in the following equivalent form:
\begin{subequations}
    \label{eq:Vietaquartictriple}
\begin{align}
  & \Lambda_1 + 3 \Lambda_2 = - \frac{8 \sigma}{\beta} \,, \label{eq:Vietaquartictriple1}\\
  & \left(\Lambda_2 - \Lambda_1\right)^3 = 512 \frac{\tau^2}{\beta^2}  \,, \label{eq:Vietaquartictriple2} \\
  & 3 \Lambda_2^2 + 6 \Lambda_1 \Lambda_2 - \Lambda_1^2 = - 96 \frac{\lambda}{\beta}  \,, \label{eq:Vietaquartictriple3} \\
  & \Lambda_1 \Lambda_2^3 = \frac{16}{\kappa \beta^2} \left(9 \kappa \lambda^2 + 4 \tau^3\right) \,. \label{eq:Vietaquartictriple4}
\end{align}
\end{subequations}
The second \eqref{eq:Vietaquartictriple2} of these equations is equivalent to
\begin{align}
  \label{eq:Vietaquartictriple22}
  \Lambda_2 - \Lambda_1 = 8 \, \sqrt[3]{\frac{\tau^2}{\beta^2}} \,,
\end{align}
where for $\sqrt[3]{\tau^2/\beta^2}$ we take the unique real cube root of $\tau^2/\beta^2$, since $\Lambda_1$ and $\Lambda_2$ need to be real-valued. From \eqref{eq:Vietaquartictriple1} and \eqref{eq:Vietaquartictriple22}, the following solutions for $\Lambda_1$ and $\Lambda_2$ at these merger points are then obtained:
\begin{align} \label{eq:triple-merger-analytic-lambda}
  \Lambda_1 &= - \frac{2 \sigma}{\beta} - 6 \, \sqrt[3]{\frac{\tau^2}{\beta^2}} \,, \qquad \qquad \qquad \Lambda_2 = - \frac{2 \sigma}{\beta} + 2 \, \sqrt[3]{\frac{\tau^2}{\beta^2}} \,.
\end{align}
Using these solutions in the remaining Vieta relations \eqref{eq:Vietaquartictriple3} and \eqref{eq:Vietaquartictriple4} then gives the following parameter constraints:
\begin{align}
  3 \lambda - 3 \beta\, \sqrt[3]{\frac{\tau^4}{\beta^4}} + \frac{\sigma^2}{\beta} = 0 \,, \qquad \qquad 2 \sigma- 3 \beta\, \sqrt[3]{\frac{\tau^2}{\beta^2}} - \frac{\beta \tau}{\kappa} = 0 \,.
\end{align}
These constraints characterize the region of the 3rd-GMG parameter space that contains the merger points with a triply repeated cosmological constant.

The merger points identified above also constrain the mass spectrum. Combining the \eqref{eq:Lambda} with the Vieta relations \eqref{eq:Vieta3rdGMG} (or combining \eqref{eq:Lambda2} and \eqref{eq:Vieta3rdTMG} in the case of 3rd-TMG) one concludes that the product of $m_1 m_2 m_3$ (or  $m_- m_+$ in the case of 3rd-TMG) is zero at a merger point.
More precisely, in 3rd-TMG, it turns out that exactly one mass eigenvalue vanishes at a merger point unless $\gamma\tau=\sigma^2$, in which case both vanish.
On the other hand, in 3rd-GMG, a double vacuum root has exactly one vanishing mass eigenvalue unless $\gamma=\tau/\theta^2$, when exactly two vanish; the third remains nonzero. At the triple vacuum root, $\Lambda_2$ of \eqref{eq:triple-merger-analytic-lambda}, exactly one eigenvalue vanishes, unless $\gamma^3=\beta^2\tau$, when all three vanish. It turns out to be impossible for exactly two eigenvalues to vanish at a triple vacuum root. In the 3rd-NMG limit, $\gamma=0$, exactly one eigenvalue vanishes at either type of merger point. Such modes with zero self-dual mass are known as ``partially massless'' \cite{Bergshoeff:2009aq,Arvanitakis:2014xna,Hohm:2012vh,Deser:2001us,Arvanitakis:2015yya}. 
It should also be noted that cases with coincident zero eigenvalues can be described by the logarithmic or squared-logarithmic wave solutions presented in \eqref{eq:gensolh2} and Appendix~\ref{app:crpt3rdtmg}.

\section{Conclusions and Outlook} \label{sec:outlook}

In this paper we have constructed the 3rd-TMG and 3rd-GMG/NMG models and studied their unitarity by linearizing them around their AdS vacua. Our main finding is that third-way deformation preserves the unitarity properties of the original model but does not improve them. Hence, 3rd-TMG provides another example of a 4th-order gravity model with bulk unitarity, like NMG and GMG, which fails to satisfy non-perturbative unitarity simultaneously.  Identifying some physically distinguishing features of these 4th-order theories is a clear goal. Similarly, 3rd-GMG/NMG provides a 5th-order model with perturbative unitarity, which is the first such example as far as we know. This remains a remarkable result, given the difficulty of constructing such models. It also shows how unique MMG \cite{Bergshoeff:2014pca} is --- being the third-way deformation of Einstein gravity.

In this paper we only focused on one type of (nontrivial) exact solutions of our (nonlinear) models, namely AdS waves. A natural continuation of this work is to search for other analytic solutions and study their physical properties. We expect an even richer class of backgrounds compared to MMG \cite{Arvanitakis:2014yja, Alishahiha:2014dma, Giribet:2014wla, Arvanitakis:2015yya, Altas:2015dfa, Deger:2015wpa, Charyyev:2017uuu, Sarioglu:2019uxv}  and EMG \cite{Chernicoff:2018hpb, Giribet:2019vbj, Giribet:2019wme} since these models are limits of ours. It would especially be interesting to find and analyze black hole solutions: in addition to warped AdS \cite{Anninos:2008fx} and Lifshitz \cite{Ayon-Beato:2009rgu} black holes, these theories might admit new types especially at their merger points.

Constructing supersymmetric extensions of 3rd-TMG and 3rd-GMG is also desirable.  Minimal supersymmetric versions of TMG \cite{Deser:1982sw}  and GMG \cite{Andringa:2009yc, Bergshoeff:2010mf}  are known. Combining this information with the method used in \cite{Deger:2022gim, Deger:2023eah} in constructing supersymmetric MMG could be a good strategy. In \cite{Chernyavsky:2020fqs} it was shown that spontaneous breaking of a local symmetry in a Chern–Simons gravity based on a Hietarinta/Maxwell algebra \cite{Hietarinta:1975fu}  gives rise to MMG \cite{Bergshoeff:2014pca}. It would be interesting to see whether models we constructed in this paper can also be obtained with this approach, which might also help with their supersymmetrization by using appropriate superalgebras. We leave investigation of these issues to the future.

\section*{Acknowledgements}

The work of J.R.~and M.C.~is supported by the Croatian Science Foundation project IP-2022-10-5980 ``Non-relativistic supergravity and applications''. This research was supported by the European Union–NextGenerationEU through the National Recovery and Resilience Plan 2021-2026.~Institutional grant of the University of Zagreb Faculty of Science ProPuBFO-1.1.3.2026. J.R.~and N.S.D.~thank the Erwin Schr\"odinger Institute in Vienna for hospitality and support via its ``Research in Teams'' programme, during part of this work. N.S.D.\ also wishes to thank the Albert Einstein Institute, Potsdam for hospitality during the final phase of this work. The work of N.S.D.\ was partially funded by the European Union–NextGenerationEU and by the Scientific and Technological Research Council of T\"urkiye (T\"ubitak) project 123N953. The views and opinions expressed are those of the authors only and do not necessarily reflect the official position of the European Union or the European Commission. Neither the European Union nor the European Commission can be held responsible for them. N.S.D.\ would like to thank the Ru{\dj}er Bo\v{s}kovi\'{c} Institute for hospitality and support through an MZ2-25 Mobility of Researchers grant.

\appendix

\section{Conventions and useful formulae} \label{app:conv}

In this paper, we use Greek indices $\mu$, $\nu$, $\rho$, $\cdots = 0, 1, 2$ for curved coordinate indices and Latin indices $a$, $b$, $c$, $\cdots = 0, 1, 2$ for flat SO$(1,2)$ indices. We adopt the mostly plus signature for the flat Minkowski metric: $\eta_{ab} = \mathrm{diag}(-1,1,1)$. We use $\varepsilon^{\mu\nu\rho}$, $\varepsilon_{\mu\nu\rho}$ for the anti-symmetric Levi-Civita tensor density, while $\epsilon^{\mu\nu\rho}$, $\epsilon_{\mu\nu\rho}$ denotes the Levi-Civita tensor. We thus have
\begin{align}
  \epsilon_{\mu\nu\rho} = e \varepsilon_{\mu\nu\rho} = \varepsilon_{abc} e_{\mu}{}^{a} e_{\nu}{}^{b} e_{\rho}{}^{c} \qquad \qquad \text{with} \qquad e = \det\left(e_{\mu}{}^{a}\right) \,.
\end{align}
The Levi-Civita tensor density is normalized as follows: $\varepsilon_{012} = 1$, $\varepsilon^{012} = -1$. When $\omega_{\mu}{}^{a}$ is given by the Levi-Civita spin-connection \eqref{eq:LComega}, one has that
\begin{align}
  \label{eq:epsRisG}
  \epsilon^{\mu\nu\rho} R[\omega]_{\nu\rho}{}^{a} = 2 G^{\mu a} \,,
\end{align}
where $G_{\mu\nu}$ is the Einstein tensor. 

\section{Critical points of 3rd-TMG}\label{app:crpt3rdtmg} 
In this appendix, we give the analysis of special loci in the parameter space of the 3rd-TMG theory, where logarithmic solutions appear. We will borrow much of the technology from Section \ref{ssec:critpoints}, proceeding analogously to the 3rd-GMG analysis, with the analog of \eqref{eq:facteqh}, now a fourth-order differential equation determining $h(u,\rho)$, and given by:
\begin{align}
  \label{eq:facteqh3rdTMG}
  \left(\partial_\rho + m - m_1\right) \left(\partial_\rho + m - m_2\right) \left(\partial_\rho + 2 m \right) \partial_\rho h(u,\rho) = 0 \,.
\end{align}
Here, $m_1$ and $m_2$ turn out to be (as expected)  the two roots of the latter quadratic polynomial in \eqref{eq:charpoly3rdTMG}. At generic points in parameter space, none of $m_1$, $m_2$, and $\pm m (= \pm 1/\ell)$ are equal, and we have four distinct commuting differential operators in \eqref{eq:facteqh3rdTMG}. Requiring that $h(u,\rho)$ is annihilated by the fourth-order differential operator gives the general solution:
\begin{align}
  \label{eq:gensolh3rdTMG}
  h(u,\rho) = f_1(u) \rme^{\rho (m_1 - m)} + f_2(u) \rme^{\rho (m_2 - m)} + f_{-1}(u) \rme^{-2 m \rho} + f_0(u) \,, 
\end{align}
where $f_{-1}(u)$, $f_{0}(u)$, $f_{1}(u)$, $f_{2}(u)$ are arbitrary functions of $u$.

We start from the characteristic quadratic polynomial for the 3rd-TMG theory, given in parentheses in \eqref{eq:charpoly3rdTMG}, with the `mass eigenvalues' denoted as $m_1$ and $m_2$ and coefficients $B$ and $C$ defined as follows:
\begin{align}
  \label{eq:quadraticBCD}
  & x^2 + B x + C \,, \qquad \qquad \qquad \text{with} \nonumber\\
  & B = - \left(\tilde{\theta} + \frac{\sigma}{\gamma}\right), \qquad\qquad\quad\qquad C = \frac{\sigma}{\gamma}\tilde{\theta} + \frac{\tau}{\gamma} \,. 
\end{align}
The discriminant of the polynomial will be denoted by $\Delta$, given for the quadratic by:
\begin{align}
  \Delta \equiv (m_1-m_2)^2 = B^2 - 4 C\,.
\end{align}
With this in mind, the following is a list of special points of the 3rd-TMG theory:
\begin{enumerate}[wide, label= {\textbf{{\underline{Case \arabic*.}}}}:, labelwidth=!, labelindent=0pt]
\item Critical points at which the two mass eigenvalues coincide, but are not equal to $\pm m$, i.e.:
\begin{align}
  m_1 = m_2 = M \neq \pm m\,.
\end{align}
In such a case, the parameter values impose:
\begin{align}
  \Delta = 0, \qquad\qquad\qquad B \neq 2 m, \qquad\qquad\qquad B \neq -2m \,,
\end{align}
and the mass eigenvalue $M$ can be solved for linearly, in terms of the polynomial coefficients:
\begin{align}
  M = -\frac{B}{2}\,.
\end{align}
Equation \eqref{eq:facteqh3rdTMG} then becomes
\begin{align}
  \left(\partial_\rho + m - M\right)^2 \left(\partial_\rho + 2 m \right) \partial_\rho h(u,\rho) = 0 \,,
\end{align}
with the most general solution
\begin{align}
  h(u,\rho) = f_1(u) \rme^{\rho (M - m)} + f_2(u) \rho \rme^{\rho (M - m)} + f_{-1}(u) \rme^{-2 m \rho} + f_0(u) \,.
\end{align}
The term $\rho \rme^{\rho(M-m)}$ is the logarithmic counterpart associated with the solution $\rme^{\rho(M-m)}$; it is dual to the logarithmic partner operator $\psi^{\textrm{log}}$ and the primary field $\psi$, respectively, in the two-dimensional logarithmic CFT. This indicates that the logarithmic CFT Hamiltonian is not diagonalizable; instead, it contains a rank-2 Jordan cell spanned by $\psi$ and $\psi^\text{log}$.

\item Critical points at which exactly one of the mass eigenvalues is equal to $\pm m$, with the other mass eigenvalue distinct from the first, and $\pm m$, i.e.:
\begin{align}
  m_1 = \pm m, \qquad m_2 \neq m_1, \qquad m_2 \neq \mp m \,.
\end{align}
At such critical points the parameters of 3rd-TMG obey a constraint:
\begin{align}
  C \pm m \left( B \pm m \right) = 0\,,
\end{align}
and the mass eigenvalue $m_2$ given by:
\begin{align}
  m_2 = - (B \pm m)\,,
\end{align}
implying an additional constraint on the parameters:
\begin{align}
  B\neq 0, \qquad\qquad\qquad B \neq \mp 2 m
\end{align}
stemming from the definition of the critical point.
As can be seen from \eqref{eq:tildeabms} and \eqref{eq:apmcmp3rdtmg}, at such a critical point exactly one of the two central charges vanishes:
  \begin{align}
    \text{for } m_1 = m \ &: \ c^-_{\mathrm{3rd-TMG}} = 0 \ \ \text{and} \ \ c^+_{\mathrm{3rd-TMG}} \neq 0 \,, \nonumber \\ \text{for } m_1 = -m \ &: \ c^+_{\mathrm{3rd-TMG}} = 0 \ \ \text{and} \ \ c^-_{\mathrm{3rd-TMG}} \neq 0 \,. \nonumber
  \end{align}
In case $m_1 = m$, equation \eqref{eq:facteqh3rdTMG} becomes
  \begin{align}
    \left(\partial_\rho + m - m_2\right) \left(\partial_\rho + 2 m \right) \partial_\rho^2 h(u,\rho) = 0 \,,
  \end{align}
  with the general solution
  \begin{align}
    h(u,\rho) &= f_2(u)\, \rme^{\rho (m_2 - m)}  + f_{-1}(u) \rme^{-2 m \rho} + f_0(u) + f_1(u) \rho  \,. 
  \end{align}
  On the other hand, for $m_1 = -m$, we have the equation
  \begin{align}
    \left(\partial_\rho + m - m_2\right) \left(\partial_\rho + 2 m \right)^2 \partial_\rho h(u,\rho) = 0 \,,
  \end{align}
  with the solution
  \begin{align}
    h(u,\rho) &= f_2(u)\, \rme^{\rho (m_2 - m)} + f_{-1}(u) \rme^{-2 m \rho} +  f_{1}(u) \rho\, \rme^{-2 m \rho} + f_0(u) \,.
  \end{align}
  In the two cases, the logarithmic solutions $f_1(u) \rho$ and $f_{1}(u) \rho\, \rme^{-2 m \rho}$ appear, associated to $f_0(u)$ and $f_{-1}(u) \rme^{-2 m \rho}$, respectively, indicating the appearance of a rank-2 Jordan cell of the Hamiltonian of the dual logarithmic CFT in either case.

  \item Critical points where one mass eigenvalue is equal to $\pm m$ and one to $\mp m$, e.g.:
  \begin{align}
    m_1 = m, \qquad m_2 = -m\,.
  \end{align}
  For such a case, the parameter space is constrained by:
  \begin{align}
    B = 0,\qquad\qquad\qquad C=-m^2\,,
  \end{align}
  and both of the central charges vanish, due to \eqref{eq:tildeabms} and \eqref{eq:apmcmp3rdtmg}
  \begin{align}
    c^\pm_{\mathrm{3rd-TMG}} = 0 \,.
  \end{align}
  The function $h(u,\rho)$ obeys the fourth order differential equation
  \begin{align}
    (\partial_\rho+2m)^2 \partial_\rho^2 h(u,\rho) = 0\,,
  \end{align}
  with the general solution given by
  \begin{align}
    h(u,\rho) &= f_0(u) + f_1(u) \, \rho  + f_{-1}(u) \, \rme^{-2 m \rho} + f_2(u) \, \rho \, \rme^{-2 m \rho} \,.
  \end{align}
  The two logarithmic solutions $f_1(u)\rho$ and $f_2(u) \rho \rme^{-2m\rho}$, associated to $f_0(u)$ and $f_{-1}(u) \rme^{-2m\rho}$, respectively, form two rank-2 Jordan blocks in the Hamiltonian of the dual logarithmic CFT.

  \item Critical points where both mass eigenvalues are equal to $\pm m$, i.e.:
  \begin{align}
    m_1 = m_2 = \pm m\,.
  \end{align}
  The parameter space of 3rd-TMG is constrained by:
  \begin{align}
    B = \mp 2 m, \qquad\qquad\qquad C = m^2\,.
  \end{align}
  In this case, again only one of the central charges vanishes, due to \eqref{eq:tildeabms} and \eqref{eq:apmcmp3rdtmg}:
  \begin{align}
    \text{for } m_1 = m_2 = m \ &: \ c^-_{\mathrm{3rd-TMG}} = 0 \ \ \text{and} \ \ c^+_{\mathrm{3rd-TMG}} \neq 0 \,, \nonumber \\ \text{for } m_1 = m_2 = -m \ &: \ c^+_{\mathrm{3rd-TMG}} = 0 \ \ \text{and} \ \ c^-_{\mathrm{3rd-TMG}} \neq 0 \,. \nonumber
  \end{align}
  The fourth-order differential equation obeyed by $h(u,\rho)$ is now:
  \begin{align}
    (\partial_\rho + 2m) \partial_\rho^3 h(u,\rho) = 0, \qquad\qquad \text{or} \qquad\qquad (\partial_\rho + 2m)^3 \partial_\rho h(u,\rho) = 0
  \end{align}
  with general solutions:
  \begin{align}
    h(u,\rho) &= f_0(u) + f_1(u) \, \rho + f_2(u) \, \rho^2 + f_{-1}(u) \, \rme^{-2 m \rho}  \,, \qquad \text{or} \nonumber \\
    h(u,\rho) &= f_0(u) + f_{-1}(u) \, \rme^{-2 m \rho} + f_1(u) \, \rho \, \rme^{-2 m \rho} + f_2(u) \, \rho^2 \, \rme^{-2 m \rho} \,,
  \end{align}
  thus giving logarithmic and doubly logarithmic solutions, associated to $f_0(u)$ and $f_{-1}(u) \, \rme^{-2 m \rho}$ in the two respective cases. In both cases, the Hamiltonian of the dual logarithmic CFT thus exhibits a Jordan cell of rank-3.
\end{enumerate}

\bibliography{references}
\bibliographystyle{utphys}

\end{document}